\documentclass[aps,pra,reprint,superscriptaddress,nofootinbib,longbibliography,floatfix]{revtex4-2}

\usepackage{amsmath,amssymb,amsthm,bm}
\usepackage{dsfont}
\usepackage{graphicx}
\usepackage{dcolumn}
\usepackage[hidelinks]{hyperref}

\newtheorem{theorem}{Theorem}
\newtheorem{proposition}{Proposition}

\newcommand{\ket}[1]{\lvert #1\rangle}

\newcommand{\tr}{\operatorname{tr}}
\newcommand{\E}{\mathbb{E}}
\newcommand{\one}{\mathds{1}}

\begin{document}

\title{Exponential hierarchy of feed-forward rounds for single-qubit measurements}

\author{Hamid Tebyanian}
\email{h.tebyanian@qmul.ac.uk}
\affiliation{School of Physical and Chemical Sciences, Queen Mary University of London, London E1 4NS, United Kingdom}

\author{Jinzhao Sun}
\email{jinzhao.sun.phys@gmail.com}
\affiliation{School of Physical and Chemical Sciences, Queen Mary University of London, London E1 4NS, United Kingdom}

\begin{abstract}
What is the sequential complexity of extracting classical information from a single copy of a quantum state? We show that a single additional round of feed-forward between single-qubit measurements can turn near-random guessing into perfect discrimination. This separation occurs at every depth, even for fully separable states. We encode a string in independent chains of unentangled qubits and show that, with single-qubit measurements, reading one parity bit without error takes as many rounds as reading the whole string.
With one fewer round, the optimal advantage over random guessing decays exponentially with the number of chains, even when measurements on each chain can depend on earlier outcomes from all the others. We establish an exact product rule for the discrimination bias, showing that adaptivity across chains offers no additional advantage. Our largest readout experiment used $72$ superconducting qubits, $36$ to generate a random string and $36$ to encode it into twelve three-qubit chains. A second round of feed-forward increased the measured success probability from $56.0\%$ to $74.52\%$, exceeding the ideal one-round optimum of $58.90\%$. Our results show a growing relative advantage of adaptive measurements as system size increases.

\end{abstract}

\maketitle
\clubpenalty=10000
\widowpenalty=10000
\brokenpenalty=10000

\section{Introduction}
\label{sec:intro}

How much of a quantum readout must be done in sequence? In photonic measurement-based quantum computation, the outcome for one photon can set the measurement basis for the next~\cite{Raussendorf2003,Prevedel2007}. On superconducting processors, feed-forward has been used for iterative phase estimation~\cite{Corcoles2021} and long-range gate teleportation~\cite{Baumer2024}. One outcome can set many bases in parallel, but each further round requires the remaining qubits to wait. In our experiment a single mid-circuit measurement took $1.38\,\mu$s.

Feed-forward can reduce the depth needed to prepare states with long-range order~\cite{Tantivasadakarn2023,Buhrman2024,FossFeig2023}. For readout, Du et al.\ hid phase information from unitary circuits below a given depth~\cite{Du2026}. Gupta, He and O'Donnell certify $n$-qubit pure states from few copies using up to $n$ layers of single-qubit measurements per copy~\cite{Gupta2025}. Their exponential lower bound on copies for some states applies when few qubits remain after an initial product measurement. It leaves open how many rounds are needed within a copy.

One can distinguish any two orthogonal pure states of qubits perfectly by measuring one qubit at a time~\cite{Walgate2000}. Higgins et al.\ showed experimentally that adapting the basis from one copy to the next can reduce the error in distinguishing two nonorthogonal qubit states~\cite{Higgins2009}. Photonic experiments have compared one round of classical communication with none in state discrimination~\cite{Lu2010} and entanglement detection~\cite{Xing2025}. For larger sets of orthogonal bipartite states~\cite{Bennett1999,WalgateHardy2002,ChitambarHsieh2014,Chitambar2014}, the number of rounds for perfect discrimination can grow with the local dimension~\cite{XinDuan2008}, even for product states~\cite{Bhunia2023}. Could we save rounds by reading just one bit of the label? In quantum data hiding~\cite{Terhal2001,DiVincenzo2002,Eggeling2002,MatthewsWehnerWinter2009,LancienWinter2013,Aubrun2015} this bit selects one of two mixtures. Lancien found a bipartite example with perfect discrimination in two rounds and vanishing one-way bias as the dimension grows~\cite{Lancien2016} which asked whether such a gap occurs at every depth.

Here we ask how much one more round of feed-forward can improve binary state discrimination on a single copy. Each party holds one qubit and all can broadcast simultaneously. We encode random bits in $k$ independent chains of $m$ qubits. Each bit sets the basis for the next. The parity of all but the first bit in each chain defines two orthogonal, fully separable mixtures. Perfect discrimination requires exactly $m-1$ rounds. With one fewer round and one measurement per qubit, the bias $2P_{\rm succ}-1$ is at most $(\sqrt3/2)^k$. We prove that the optimal bias is the product of the individual biases, even with access to all earlier outcomes across chains. The separation remains exponential in $k$ for weak and repeated measurements at fixed $m$.

We then experimentally studied the above result on an IBM superconducting processor by comparing one and two rounds for $1,2,4,8$ and $12$ three-qubit chains in parallel.
The largest readout test used $72$ qubits, $36$ to encode the state and $36$ to generate the random labels. We read the parity correctly in $74.5\%$ of $80\,000$ two-round shots and $56.0\%$ of $20\,000$ one-round control shots (the ideal one-round optimum of $58.90\%$). Assuming ideal product preparation, independent coins with fixed biases and no label leakage, each of the five runs on three-qubit chains rules out a one-round readout at the $1\%$ level, even allowing arbitrary local operations. 
The measured two-round bias exceeded the ideal one-round optimum by a factor of 1.05 for one three-qubit chain and 2.76 for twelve chains, demonstrating a clear growing advantage of adaptive measurements with increasing system size. 


\section{Chains and rounds}\label{sec:chains}

\begin{figure}[t]
\centering
\includegraphics[width=\columnwidth]{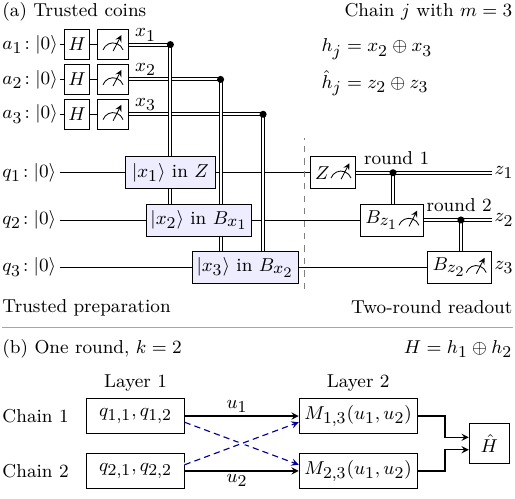}
\caption{\label{fig:protocol}(a) Two-round readout of chain $j$ with $m=3$. The coins set the preparation phases. Outcomes $z_1$ and $z_2$ select the next two bases. (b) One round for two chains. Either final measurement may use both first-layer records $u_1,u_2$. The guess for $H=h_1\oplus h_2$ may use all outcomes.}
\end{figure}

How well can we distinguish two equally likely states given one copy and $w$ rounds? For one chain we choose independent uniform bits $x_1,\dots,x_m$ and prepare qubit $1$ in $\ket{x_1}$ and qubit $i\ge2$ in the eigenstate of $B_{x_{i-1}}$ with eigenvalue $(-1)^{x_i}$, where $B_0=Z$ and $B_1=X$ (Fig.~\ref{fig:protocol}). The chain hides $h=x_2\oplus\cdots\oplus x_m$. For $k$ independent chains with parities $h_j$, we denote by $\rho_b^{(k)}$ the mixture conditioned on $H=\bigoplus_j h_j=b$, for $b=0,1$. The two states are fully separable and orthogonal, since at the first position where two strings differ in a chain they give orthogonal states in the same basis. The parties give one guess for $H$ from all $km$ qubits.

The two-qubit chain uses the product basis of Groisman and Vaidman~\cite{Groisman2001}. Grouping qubits $1$ and $3$ of the three-qubit chain into one party gives the $2\otimes4$ basis studied by Croke and Barnett~\cite{Croke2017}. Two rounds identify the basis state, whereas one-way communication succeeds with probability at most $\cos^2(\pi/8)$. With three separate parties we can guess the parity with this same probability by measuring the third qubit alone along $(\hat z-\hat x)/\sqrt2$. Its mean outcome is $(-1)^{x_2\oplus x_3}/\sqrt2$ in either basis.

A readout with $w$ rounds has $w+1$ layers. A single-pass readout measures each qubit once by an arbitrary positive operator-valued measure (POVM) on that qubit. The parties in a layer broadcast their outcomes together. The choice of qubits and POVMs may depend on all earlier outcomes and on shared randomness. With arbitrary local operations each party may apply an instrument in every layer and retain local ancillas. The parties share no other quantum resource. For a guess $g(z)\in[-1,1]$ computed from the record $z$, the bias is $\E[(-1)^H g(z)]$, equal to $2P_{\rm succ}-1$ for a guess $g=\pm1$ of $(-1)^H$.

\begin{theorem}[Hierarchy of rounds]\label{thm:rounds}
For $k\ge1$ independent chains of $m\ge2$ qubits with uniform labels, ideal preparation and one qubit per party, $m-1$ rounds are necessary and sufficient to read $H$ without error. With at most $m-2$ rounds the single-pass bias is at most $(\sqrt3/2)^k$, attained with $m-2$ rounds for $m\ge3$. Without feed-forward it is at most $2^{-k/2}$. For arbitrary local operations with at most $m-2$ rounds the optimal bias is $c_m^k$, where $c_m$ is the optimum for one chain at the same depth. We have $c_m<1$, $c_2=1/\sqrt2$, $c_3=\sqrt3/2$ and $c_4\ge0.8697$.
\end{theorem}
With one fewer round, even allowing repeated measurements, the optimal success probability is $(1+c_m^k)/2$.

For perfect readout we measure qubit $1$ in $Z$ and each subsequent qubit in the basis given by the previous outcome. With fewer than $m$ layers a single-pass readout must measure some qubit before receiving the outcome of its predecessor. In the first such layer take the qubit $j+1$ furthest along the chain. Its POVM is independent of $x_j$ since all earlier measurements were on a prefix ending before qubit $j$. Once the POVM is fixed we reveal every bit except $x_{j+1}$. Even with this information the parties still have to guess $x_{j+1}$ to obtain the parity.

Write the POVM effects as $w_u(\one+\bm n_u\cdot\bm\sigma)/2$ and let $s$ be the projection of $\bm n_u$ on the preparation axis. Given this axis and outcome $u$, the probabilities of $x_{j+1}=0,1$ are $(1\pm s)/2$. Only qubit $j+2$, if present, carries further information on $x_{j+1}$. Its two possible states have squared overlap $1/2$, giving a Helstrom bound~\cite{Helstrom1976} of $\sqrt{(1+s^2)/2}$ on the conditional bias. Averaging over $X,Z$ and the outcomes with weights $w_u/2$ gives $\E s^2\le1/2$ since $|\bm n_u|\le1$. The mean bias is then at most $\sqrt3/2$. For $j+1=m$ the conditional bound is $|s|$, giving $1/\sqrt2$ on average. This case always applies without feed-forward (Theorem~S1 of the Supplemental Material~\cite{SM}).

For $m\ge3$ we attain $\sqrt3/2$ in $m-2$ rounds. Read qubits $1,\ldots,m-2$ in order and measure qubit $m-1$ along $(\hat z+\hat x)/\sqrt2$ together with qubit $m-2$. For outcome $u=\pm1$ put $t=u/\sqrt2$. Measuring the last qubit along $(1+t)\hat z-(1-t)\hat x$ gives the parity of the last two labels with bias $\sqrt{(1+t^2)/2}$. The earlier labels are known.

Can adapting measurements across chains help?

\begin{proposition}[Exact XOR lemma for adaptive quantum measurements]\label{prop:product}
For $k$ independent binary discrimination tasks on disjoint sets of parties let $\beta_w(h_j)$ be the optimal bias for guessing $h_j$ alone in at most $w$ rounds. For $H=\bigoplus_j h_j$,
\[
  \beta_w(H)=\prod_{j=1}^k\beta_w(h_j).
\]
This holds for single-pass and arbitrary local readouts separately, even with access to all earlier outcomes.
\end{proposition}

This indicates that for independent binary state discrimination tasks on disjoint sets of parties, the optimal bias for predicting the parity of their answers is exactly the product of the individual optimal biases at the same feed-forward depth. This above proposition is independent of the chain construction considered in this work.

For the two chains in Fig.~\ref{fig:protocol}(b) separate readouts already attain the optimal one-round bias $(\sqrt3/2)^2=3/4$.

Write $\rho_b=\rho_b^{(1)}$. Given $H=b$, the $2^{k-1}$ choices of $h_1,\ldots,h_{k-1}$ are equally likely and each fixes $h_k$. Thus
\[
\rho_b^{(k)}=\frac{1}{2^{k-1}}
\sum_{\substack{h_1,\ldots,h_k\\ h_1\oplus\cdots\oplus h_k=b}}
\bigotimes_{j=1}^k \rho_{h_j}.
\]
Conditioning on $H$ correlates the chains, but the difference of the states weighted by their priors factorises as
\[
\frac{\rho_0^{(k)}-\rho_1^{(k)}}2
=\left(\frac{\rho_0-\rho_1}2\right)^{\otimes k}.
\]
On the left each product therefore has coefficient $2^{-k}(-1)^H=\prod_j[(-1)^{h_j}/2]$, exactly as in the tensor power on the right.
For general tasks the factor for task $j$ is $P(h_j=0)\rho_{j,0}-P(h_j=1)\rho_{j,1}$, where $\rho_{j,b}$ is the state given $h_j=b$. For each first-layer record the unnormalised difference retains this product form. By induction, the remaining layers contribute at most the product of their separate optima even if the next operations depend on the whole record. For fixed shared randomness the sum over first-layer records factorises across the tasks. Separate readouts in parallel attain the product for both classes (Proposition~S1).

For an ideal chain, consider a perfect readout of $h$ with countably many fine-grained records. Each record of nonzero probability identifies the entire string, including $x_1$ (Proposition~S3). If both values of $x_{m-1}$ were possible, the effect on qubit $m$ would have to exclude one eigenstate of $Z$ and one of $X$ to fix the parity. A nonzero qubit effect cannot exclude both. Working backwards fixes the earlier labels and forces the first informative operation on each qubit to follow that on its predecessor. Since a finite-outcome protocol attains the optimum at fixed depth, $c_m<1$ (Theorem~S2).

For three qubits the one-round bound holds for arbitrary local operations (Proposition~S2). With four qubits, measuring qubit $2$ weakly and then measuring it again gives a bias of $0.86975$ in two rounds, above $\sqrt3/2$. Reading the first $m-4$ labels before applying this protocol gives a strict advantage over single-pass readout at $m-2$ rounds for every $m\geq4$ (Sec.~S3).

With $w$ rounds we can read a specified label $x_i$ exactly if $i\leq w+1$. Otherwise we start at qubit $i-w$ along $(\hat z+\hat x)/\sqrt2$. If the previous label is zero with posterior probability $p$, we measure the next qubit along $p\hat z+(1-p)\hat x$. This takes the squared bias from $(2p-1)^2$ to $p^2+(1-p)^2$, halving its distance from one at each step. We reach bias $\sqrt{1-2^{-(w+1)}}$ on $x_i$ (Sec.~S4). Thus four rounds suffice for $99\%$ accuracy on any specified bit. At the same accuracy the parity requires $m-1$ rounds in the single-pass model.

For the experiment we need a bound for independent bits with biases $\eta_i=P(x_i=1)-\frac12$. Put $Q_i=\frac12+2\eta_i^2$. For an ideal chain a single-pass readout with at most $m-2$ rounds has bias at most $\beta(\bm\eta)=\min\{1,\max_{1\le j<m}b_j\}$, where
\begin{equation}
b_j=\begin{cases}
\sqrt{3Q_jQ_{j+1}}, & j<m-1,\\
\sqrt{Q_{m-1}(1+8\eta_m^2)}, & j=m-1.
\end{cases}
\label{eq:beta-eta}
\end{equation}

Averaging the Helstrom bound with the biased priors gives Eq.~\eqref{eq:beta-eta} (Theorem~S1).
For $m=2$ only the last term enters. The leading correction is quadratic in the coin biases.

Suppose instead that the source delivers a product state, each qubit depending only on its own bit and, where applicable, the preceding bit. Let every Bloch vector lie within distance $\varrho$ of its ideal value. For uniform labels, $m\ge3$ and $\varrho\le0.2$, the maximum bias over these sources and single-pass readouts with at most $m-2$ rounds is
\begin{equation}
\beta_\varrho=\tfrac12\sqrt{3+2C-C^2},\quad
C=\sin\!\big(4\arcsin(\varrho/2)\big).
\label{eq:beta-rho}
\end{equation}
The last two qubits attain it when the two preparation axes of the penultimate qubit tilt towards each other and those of the last qubit tilt apart. For $m=3$ the same maximum holds for arbitrary local operations with at most one round. Corollaries~S1 and S2 give the bounds for biased labels.

\section{A coin-randomised test}\label{sec:protocol}

In each shot we prepare $km$ coin qubits in $\ket+$ and measure them to obtain a fresh label $x_{j,l}$ for qubit $l$ of chain $j$. Two $\sqrt X$ pulses with phases set by the relevant labels prepare each data qubit. For the readout record $z_i$ in shot $i$ we use
\begin{equation}
X_i=(-1)^{H_i}\,g(z_i),\qquad\hat W=\frac1N\sum_{i=1}^NX_i ,
\label{eq:Xi}
\end{equation}
where $g(z)=\prod_j(-1)^{z_{j,2}\oplus\cdots\oplus z_{j,m}}$.

The coin record lets us score the guess. A readout with access to it could return the parity without measuring a data qubit. Let $\mathcal F_{i-1}$ contain the previous records and the classical memory of the readout. Given this history, the current labels and the readout's initial classical information and random seed, we assume that the source supplies the ideal product state for those labels (A1). Conditional on the history the coins are independent with fixed unknown biases $\eta_{j,l}$ (A2). The readout learns the current labels only through the data qubits. Its additional classical information and fresh randomness are jointly independent of the labels given the history (A3). Under the null hypothesis (H0) every shot uses a single-pass readout with at most $m-2$ rounds. The strategy may change from shot to shot.

For a run of $N$ shots at level $\delta\in(0,1)$, set $\epsilon_W=\sqrt{2\ln(2/\delta)/N}$ and $\epsilon_c=\sqrt{\ln(4km/\delta)/(2N)}$. Let $\hat\eta_{j,l}$ be the observed frequency of $x_{j,l}=1$ minus $\frac12$ and $c_{j,l}=\min\{\frac12,|\hat\eta_{j,l}|+\epsilon_c\}$.

\begin{theorem}[Soundness of the feed-forward test]\label{thm:sound}
Assume ideal product preparation (A1), independent coins with fixed biases (A2) and no label leakage (A3). If every shot uses a single-pass readout with at most $m-2$ rounds, then
\begin{equation}
\Pr\Big[\hat W>\prod_{j=1}^k\beta(\bm c_j)+\epsilon_W\Big]\le\delta,
\label{eq:rule}
\end{equation}
even when the strategy depends on all previous shots. A score above this line rejects (H0) at level $\delta$.
\end{theorem}

Under these assumptions the product rule bounds $\E[X_i\mid\mathcal F_{i-1}]$ by $\prod_j\beta(\bm\eta_j)$. We allocate $\delta/2$ to fluctuations of the score and $\delta/2$ to estimating the coin biases (Sec.~S5). The infimum $\delta^\ast$ of the rejecting levels, set to one if none rejects, is a valid $p$-value. The test asks whether $m-2$ rounds suffice for the entire run. It does not count how many shots used more rounds.

The last case of Eq.~\eqref{eq:beta-eta} alone bounds readouts without feed-forward. For $m=3$ and the ideal source, Proposition~S2 covers arbitrary local operations in one round. Replace each factor in Eq.~\eqref{eq:rule} by $b+2c_{j,3}(1-b)$, with $b=\min\{1,\sqrt{3Q_{j,1}Q_{j,2}}\}$ and $Q_{j,l}=1/2+2c_{j,l}^2$. For a product source with errors we use the corresponding bounds in Eq.~\eqref{eq:rule}. The source tolerance is the supremum of the radii for which the run still rejects at $\delta=0.01$.

\section{Experiment}\label{sec:experiment}

We used nonadjacent qubits of the $156$-qubit Heron processor \texttt{ibm\_\allowbreak pittsburgh}. The circuits use $\sqrt X$ pulses, virtual $Z$ rotations, measurements and operations conditioned on single bits. We programmed no two-qubit gates and restored the same phase frame for all labels. Neither check establishes (A1) or isolation from the coin records.

\begin{figure}[t]
\centering
\includegraphics[width=\columnwidth]{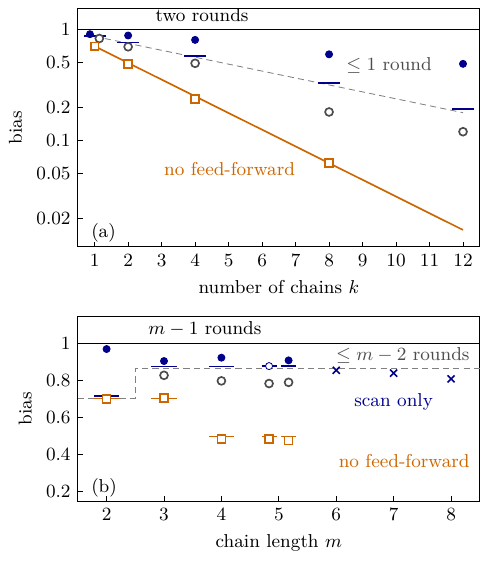}
\caption{\label{fig:results}Parity bias for (a) $k$ three-qubit chains and (b) one chain of length $m$. Blue circles give $\hat W$ for $m-1$ rounds, filled for rejections, and blue bars the decision lines. Grey circles give the control with $m-2$ rounds. Black and dashed lines are the respective ideal single-pass optima. Orange squares and lines give the measured and ideal scores without feed-forward. In (a) the circles at $k=1$ are offset and the fixed score $-0.002$ at $k=12$ is off scale. In (b) the margins at $m=5$ are $-0.0017$ on the left and $+0.0316$ for the declared repetition on the right. Crosses give scan predictions only.}
\end{figure}

In the witness circuit we measure qubit $1$ in $Z$ and apply a Hadamard gate to each subsequent qubit if the preceding outcome is one. A mid-circuit measurement takes $1.38\,\mu$s. The last qubit waits for $m-1$ such measurements. Before each campaign we scanned the phase accumulated by the waiting qubits and compensated it by virtual rotations. We fixed the chains, compensations, compiled circuits, code and decision rule before each submission (Sec.~S6). Under (A1) to (A3), all twelve runs exclude readout without feed-forward (Table~S4). Nine also reject (H0) at the pre-registered level $\delta=0.01$ per run (Table~\ref{tab:runs}). Comparing the $p$-values with $0.01/12$ afterwards gave the same decisions.

\begin{table}[!tb]
\caption{\label{tab:runs}All twelve runs with $N=80\,000$ witness shots each. The decision line of Eq.~\eqref{eq:rule} at $\delta=0.01$ is rounded up. We give $p=\delta^\ast$ for (H0) and the two control scores. For $m=2$ the fixed control already uses $m-2$ rounds. The dagger marks the declared repetition.}
\begin{ruledtabular}
\begin{tabular}{@{}ccccccc@{}}
$m$ & $k$ & $\hat W$ & line & $\log_{10}p$ & $m-2$ rounds & fixed\\ \hline
2 & 1 & 0.9718 & 0.7192 & $-784.3$ & -- & 0.702 \\
3 & 1 & 0.9068 & 0.8780 & $-25.8$ & 0.830 & 0.706 \\
3 & 2 & 0.8827 & 0.7628 & $-207.8$ & 0.698 & 0.488 \\
3 & 4 & 0.8058 & 0.5759 & $-481.3$ & 0.496 & 0.236 \\
3 & 8 & 0.5974 & 0.3304 & $-537.5$ & 0.181 & 0.063 \\
3 & 12 & 0.4904 & 0.1919 & $-644.1$ & 0.120 & $-0.002$ \\
4 & 1 & 0.9249 & 0.8780 & $-53.2$ & 0.800 & 0.484 \\
4 & 2 & 0.8447 & 0.7627 & $-114.8$ & 0.632 & 0.236 \\
5 & 1 & 0.8795 & 0.8813 & $-1.4$ & 0.785 & 0.486 \\
5 & 2 & 0.7556 & 0.7659 & $0.0$ & 0.594 & 0.224 \\
5$^\dagger$ & 1 & 0.9104 & 0.8788 & $-28.4$ & 0.792 & 0.477 \\
5$^\dagger$ & 2 & 0.7600 & 0.7633 & $-1.0$ & 0.485 & 0.240
\end{tabular}
\end{ruledtabular}
\end{table}

\subsection{One and two rounds of feed-forward}

All five runs on three-qubit chains reject (H0), with $p=1.7\times10^{-26}$ for one chain and $8.8\times10^{-645}$ for twelve (Fig.~\ref{fig:results}a). With twelve chains on $36$ data and $36$ coin qubits we guessed the parity correctly in $59\,616$ of $80\,000$ shots, giving $\hat W=0.4904$ against a line of $0.1919$. In the one-round control we measured qubits $1$ and $2$ together. The bisector outcome on qubit $2$ set the tilted axis on qubit $3$, whose outcome alone gave the guess for that chain. This control attains the single-pass bound for ideal preparation and uniform labels. Its measured bias was $0.120$. Allowing arbitrary local operations with at most one round raises the line to $0.2029$ for twelve chains. This corresponds to a rejection threshold of $60.15\%$ correct guesses. All five runs also reject this hypothesis for the ideal source ($p\le1.5\times10^{-20}$).

The score per chain $\hat W^{1/k}$ was between $0.938$ and $0.947$ for $k=2,4,8,12$. With one chain we obtained $0.9068$. In this run the first $375$ recorded shots of each witness circuit gave a pooled score of $0.073$ and the rest $0.939$. We retained all shots. The fixed control was within three nominal standard errors of $2^{-k/2}$ in all five runs.

In a separate three-qubit control we used independent ancilla outcomes to drive the two conditional Hadamard gates. Ideally both bases are correct in a quarter of the shots and a wrong basis randomises at least one parity outcome. We measured $0.250$ with the ancillas and $0.945$ with the data outcomes. Both ancilla outcomes agreed with the data outcomes in $9975$ of $40\,000$ shots. On this subset the score was again $0.945$.

\subsection{Increasing the chain length}

The single chains of $m=2,3,4$ qubits reject (H0) with limits of zero, one and two rounds, respectively (Fig.~\ref{fig:results}b). Two four-qubit chains also reject the two-round hypothesis. Neither five-qubit run rejected in the first campaign, about seven hours after the scan. Before a new scan we declared one repetition with a different layout and a stricter selection criterion. One chain gave $76\,416$ correct guesses, or $0.9104$ against $0.8788$ ($p=3.7\times10^{-29}$), and two chains gave $0.7600$ against $0.7633$. Only the one-chain repetition rejects (H0) with a limit of three rounds. In the first one-chain run the last-qubit error rate rose from $0.03$ to $0.07$ and recovered. In the two-chain repetition it reached $0.13$ on qubit 106 (Sec.~S6). For six, seven and eight qubits the best scan predictions of $0.857$, $0.841$ and $0.810$ fell below the submission threshold.

\subsection{Sensitivity to the source}

Among the rejecting runs the largest observed absolute coin bias was $0.019$. These runs still reject for conditionally independent coins with biases bounded by $0.091$ in every shot (Sec.~S5).

In all eight rejecting runs with $m\ge3$ the largest measured Bloch-vector displacement exceeded the pre-registered single-pass tolerance. In the retrospective calculation with Corollary~S1, six of the eight maxima lie below the revised tolerances (Table~S7). For twelve three-qubit chains the single-pass tolerance rises from $0.07406$ to $0.16007$, compared with a measured maximum of $0.08311$. Even allowing arbitrary local operations in one round, a stipulated radius of $0.10$ gives a line of $0.3786$ against $0.4904$. For the successful five-qubit run the measured maximum of $0.06990$ still exceeds the revised single-pass tolerance of $0.05942$.

The tomography circuits ran before the witness circuits. Holding the measured directions fixed and allowing the vectors to extend to the Bloch sphere gave a smallest positive margin of $0.01670$ for one three-qubit chain. Using only the second half of tomography reduced it to $0.01069$. These estimates include measurement errors and give no confidence bound on preparation errors during the witness shots.

The scores of chains 1 and 11 in the twelve-chain run had correlation $0.051$. Since the product rule allows classical coordination, this correlation alone cannot identify a departure from product preparation (Sec.~S6).

\section{Discussion}

For $m\ge3$ the single-chain decision line stays near $0.878$ at our sample size and small coin biases. Each added qubit waits one layer longer. The margin in the successful five-qubit run was $0.032$. Increasing $k$ at fixed $m=3$ lowered the bound faster than the measured bias without adding a layer. The ratio of the measured two-round bias to the ideal one-round optimum $(\sqrt3/2)^k$ increased from $1.05$ for one chain to $2.76$ for twelve. Resolving a bias of order $0.94^k$ at fixed relative precision would itself require exponentially many shots.

To read any specified label with error $\epsilon$ we need at most $O(\log(1/\epsilon))$ rounds, independent of $m$. To read the parity with error below $(2-\sqrt3)/4$ we need $m-1$ rounds for single-pass measurements. Whether $c_m$ stays bounded away from one for repeated measurements is open. Even at fixed $m\ge4$ we would need an explicit upper bound below one to test such readouts. Two parties sharing a chain could measure their own qubits jointly, and then our bound no longer applies. Lancien's question therefore remains open, as does the number of rounds needed to certify a pure state from few copies~\cite{Gupta2025}.

\begin{acknowledgments}
This project was funded and supported by the UK National Quantum Computing Centre [NQCC200921], which is a UKRI Centre and part of the UK National Quantum Technologies Programme (NQTP), including access to IBM Quantum services. The views expressed are those of the authors and do not reflect the official policy or position of IBM or the IBM Quantum team.
J.S. acknowledges support from Schmidt Sciences LLC.
\end{acknowledgments}

\nocite{Winkler1988,Azuma1967,Hoeffding1963,Chitambar2011,LiuGeorgeChitambar2023,DiVincenzo2004,ChitambarHsieh2017,Klauck2007,Girish2024}

\bibliography{refs}

\widetext
 
\newtheorem{lemma}{Lemma}
 
\newtheorem{corollary}{Corollary}

\begin{center}
  {\bfseries Supplemental Material for ``Exponential hierarchy of feed-forward rounds for single-qubit measurements'' \par}
\end{center}

\setcounter{section}{0}
\setcounter{proposition}{0}

\setcounter{subsection}{0}
\setcounter{equation}{0}
\setcounter{figure}{0}
\setcounter{table}{0}
\setcounter{lemma}{0}
\setcounter{theorem}{0}
\setcounter{corollary}{0}

\setcounter{secnumdepth}{3}
\renewcommand{\thesection}{S\arabic{section}}
\renewcommand{\thesubsection}{\thesection.\arabic{subsection}}
\makeatletter\def\p@subsection{}\makeatother
\renewcommand{\theequation}{S\arabic{equation}}

 \renewcommand{\thetheorem}{S\arabic{theorem}}
\renewcommand{\thelemma}{S\arabic{lemma}}

\renewcommand{\thelemma}{S\arabic{lemma}}
\renewcommand{\theproposition}{S\arabic{proposition}}
\renewcommand{\thecorollary}{S\arabic{corollary}}
\renewcommand{\thefigure}{S\arabic{figure}}
\renewcommand{\thetable}{S\arabic{table}}

\newcommand{\sign}{\operatorname{sign}}

Unprefixed equation and statement numbers refer to the Letter.

\section{Readouts with rounds and the product rule}\label{sm:rounds}

A single-pass readout with $w$ rounds of feed-forward measures each qubit once by a POVM on that qubit alone, in one of $t=w+1$ layers. All qubits in a layer broadcast their outcomes together. The choice of qubits and POVMs in the next layer may depend on all earlier outcomes and on shared randomness. A qubit left out of a readout can be assigned the single effect $\one$ in the last layer. Unless we specify arbitrary local operations, readout will mean a single-pass readout.

For a Hermitian operator $A$, effects $M_z$ and a guess $g(z)\in[-1,1]$, we have $\sum_zg(z)\tr(M_zA)\le\sum_z|\tr(M_zA)|$. Equality holds for $g(z)=\sign\tr(M_zA)$. We denote the supremum of the latter sum over readouts with $t$ layers by $V_t(A)$. Shared randomness averages these sums and cannot increase the supremum.

For arbitrary local operations each qubit may undergo an instrument in each layer. Its party may use a larger local system and retain it between layers. Different parties have no shared quantum resource apart from the input. We can resolve each operation into its Kraus operators, since giving the later layers and the guess the refined outcome cannot lower the optimum. A complete record $z$ specifies a composite Kraus operator $L_z^{(i)}$ for each qubit $i$ and an effect $M_z=\bigotimes_iF_z^{(i)}$ with $F_z^{(i)}=L_z^{(i)\dagger}L_z^{(i)}$. We write $V_t^{\rm loc}(A)$ for the corresponding supremum, so $V_t(A)\le V_t^{\rm loc}(A)$. The definition extends to finite-dimensional local systems. In both classes $t$ layers use $t-1$ rounds. We write sums over outcomes, with integrals understood for continuous outcomes.

For a bit $h_j$ with conditional states $\rho_{j,b}$, put $A_j=P(h_j=0)\rho_{j,0}-P(h_j=1)\rho_{j,1}$. The optimal bias $\beta_w^\star(h_j)$ is $V_{w+1}(A_j)$ for a single pass and $V_{w+1}^{\rm loc}(A_j)$ for arbitrary local operations. Independence and $(-1)^H=\prod_j(-1)^{h_j}$ give $\bigotimes_j A_j$ for the overall parity. This gives Proposition~1 of the Letter from the more general statement below.

\begin{proposition}[Product rule]\label{prop:product}
Let $A_1,\dots,A_k$ be Hermitian operators on disjoint sets of qubits. Then $V_t(A_1\otimes\dots\otimes A_k)=\prod_jV_t(A_j)$ and $V^{\rm loc}_t(A_1\otimes\dots\otimes A_k)=\prod_jV^{\rm loc}_t(A_j)$ for every number $t$ of layers, even when the operations on one set use the earlier outcomes of all sets.
\end{proposition}

\begin{proof}[Proof of Proposition~\ref{prop:product}]\label{proof:prop:product}
Fix the shared randomness. For first-layer outcomes $(z_1,\dots,z_k)$ the remaining operator is $\bigotimes_jA_j(z_j)$, where $A_j(z_j)$ is the partial trace of $(E^{(j)}_{z_j}\otimes\one)A_j$ over the qubits measured in set $j$ with effect $E^{(j)}_{z_j}$. If all its qubits are measured, the set leaves a scalar $c$, for which $V_{t-1}(c)=|c|$. If none is measured it leaves $A_j$, and $V_{t-1}(A_j)\le V_t(A_j)$ since a layer may be empty. For a single layer the sum over outcomes factorises directly. By induction, even a continuation chosen from the whole first record has value at most $\prod_jV_{t-1}(A_j(z_j))$. Summing over the first outcomes gives
\[
\prod_j\sum_{z_j}V_{t-1}(A_j(z_j))\le\prod_jV_t(A_j).
\]
For the opposite inequality one can run separate readouts arbitrarily close to the suprema in parallel. For local operations with first-layer Kraus operators $K^{(j)}_{z_j}$ on set $j$, replace $A_j(z_j)$ by $K^{(j)}_{z_j}A_jK^{(j)\dagger}_{z_j}$ and start the induction at $V^{\rm loc}_0(A)=|\tr A|$.
\end{proof}

\section{The chain and its hierarchy of rounds}\label{sm:chain}

A chain of $m$ qubits holds independent bits $x_1,\dots,x_m$ with $P(x_i=1)=\frac12+\eta_i$, which are uniform when all $\eta_i$ vanish. In the ideal source qubit $1$ is in the state $\ket{x_1}$ of the basis $Z$ and every later qubit $i$ is in the state $\ket{x_i}$ of the basis $B_{x_{i-1}}$, where $B_0=Z$ and $B_1=X$ and $\ket{x}$ denotes the eigenvector of the basis operator with the eigenvalue $(-1)^x$. With $\bm o_0=\hat z$ and $\bm o_1=\hat x$ the ideal Bloch vector of qubit $i\ge2$ is therefore $(-1)^{x_i}\bm o_{x_{i-1}}$ and that of qubit $1$ is $(-1)^{x_1}\hat z$.

We call a source a product source with errors of at most $\varrho$ if for all values of the labels it delivers a product $\tau(x)=\bigotimes_i\tau_i$ of single-qubit states in which $\tau_1$ depends on $x_1$ alone, $\tau_i$ depends on $x_{i-1}$ and $x_i$ alone, and the Bloch vector of every $\tau_i$ lies within the distance $\varrho$ of its ideal value. The chain hides the parity $h=x_2\oplus\dots\oplus x_m$ of all labels after the first, and for a guess $g$ of this bit the mean of $(-1)^hg$ is $\sum_zg(z)\tr(M_z\tilde A_h)$ with
\begin{equation}
\tilde A_h=\sum_xp(x)\,(-1)^{h(x)}\,\tau(x),
\label{eq:chain-A}
\end{equation}
which for uniform labels is half the difference of the two states with $h=0$ and $h=1$. We write $Q_i=\frac12+2\eta_i^2$ for the sum of the squared probabilities of the two values of $x_i$.

\begin{lemma}\label{lem:qubit}
Let $E_u=\frac12w_u(\one+\bm n_u\cdot\bm\sigma)$ be the effects of a POVM on one qubit, with $w_u=\tr E_u$ and $|\bm n_u|\le1$, and let $\mathsf M=\sum_u\frac12w_u\,\bm n_u\bm n_u^{\mathsf T}$. Then $\sum_uw_u=2$, $\sum_uw_u\bm n_u=0$, and $\mathsf M$ is positive semidefinite with $\tr\mathsf M\le1$. For a unit vector $\bm o$ and vectors $\bm r_s=(-1)^s\bm o+\bm d_s$ with $|\bm d_s|\le\varrho$, $s=0,1$, the numbers $\tau_{u,s}=\bm n_u\cdot\bm r_s$ and $y=(\bm o^{\mathsf T}\mathsf M\bm o)^{1/2}$ satisfy
\begin{equation}
\sum_u\frac{w_u}2\tau_{u,s}=0,\qquad\sum_u\frac{w_u}2\tau_{u,s}^2\le(y+\varrho)^2,\qquad-(y+\varrho)^2\le\sum_u\frac{w_u}2\tau_{u,0}\tau_{u,1}\le2\varrho^2.
\label{eq:qubit-moments}
\end{equation}
\end{lemma}

\begin{proof}[Proof of Lemma~\ref{lem:qubit}]\label{proof:lem:qubit}
The effects sum to $\one$, which gives the two sum rules and the first relation, and $\tr\mathsf M=\sum_u\frac12w_u|\bm n_u|^2\le1$ bounds every eigenvalue of $\mathsf M$ by one. The other two sums are the quadratic forms $\bm r_s^{\mathsf T}\mathsf M\bm r_s$ and $\bm r_0^{\mathsf T}\mathsf M\bm r_1$. The Cauchy-Schwarz inequality for the form $\mathsf M$ gives $|\bm o^{\mathsf T}\mathsf M\bm d|\le y\varrho$ and $|\bm d_0^{\mathsf T}\mathsf M\bm d_1|\le\varrho^2$, so $\bm r_s^{\mathsf T}\mathsf M\bm r_s\le y^2+2y\varrho+\varrho^2$, whereas $\bm r_0^{\mathsf T}\mathsf M\bm r_1=-y^2+\bm o^{\mathsf T}\mathsf M(\bm d_1-\bm d_0)+\bm d_0^{\mathsf T}\mathsf M\bm d_1$ lies between $-(y+\varrho)^2$ and $-y^2+2y\varrho+\varrho^2\le2\varrho^2$.
\end{proof}

\begin{theorem}[Hierarchy of rounds]\label{thm:chain}
Let the source of the chain be a product source with errors of at most $\varrho\le\frac12$, and put $\kappa=2\varrho+\varrho^2$ and $a=(1+\sqrt2\varrho)^2$. Every single-pass readout with $w\le m-2$ rounds satisfies
\begin{gather}
\sum_z|\tr(M_z\tilde A_h)|\le\max\{B_1,\dots,B_{m-2},B_{\rm last}\},\label{eq:chain-bound}\\
B_j=\Big(Q_j\big[Q_{j+1}(2+a)+2\kappa(1-Q_{j+1})(1+2\varrho^2)\big]\Big)^{1/2},\qquad B_{\rm last}=\Big(Q_{m-1}\big[8\eta_m^2+a\big]\Big)^{1/2},\nonumber
\end{gather}
and $B_{\rm last}$ alone bounds every readout without feed-forward. For the ideal source the bounds are $B_j=(3Q_jQ_{j+1})^{1/2}$ and $B_{\rm last}=(Q_{m-1}(1+8\eta_m^2))^{1/2}$, which for uniform labels equal $\sqrt3/2$ and $1/\sqrt2$. For the ideal source with uniform labels the value $\sqrt3/2$ is attained with $w=m-2\ge1$ rounds and $m-1$ rounds read $h$ without error. For $k$ chains with independent labels, each with a product source of its own, the bias for the parity of their hidden bits is at most the product of the bounds of the chains for readouts with at most $m-2$ rounds, and $m-1$ rounds read it without error in the ideal case.
\end{theorem}

\begin{proof}[Proof of Theorem~\ref{thm:chain}]\label{proof:thm:chain}
Fix the shared randomness. Given a record $a$ up to the start of layer $t$, let $S(a)$ be the set of qubits to be measured in that layer. We call $a$ broken if $S(a)$ contains a qubit $i+1$ whose predecessor $i$ was not measured in an earlier layer. Until the first broken record the measured qubits form a prefix $1,\dots,p$, possibly empty. The next layer can add at most qubit $p+1$ without breaking the record. Since $w+1\le m-1$, every complete path has a first broken record.

At the first such record put $j+1=\max S(a)$. Then $j+1\ge p+2$, so neither $j$ nor $j+1$ was measured earlier. Qubit $j+2$, when it exists, will be measured in a later layer. We bound the sum of $|\tr(M_z\tilde A_h)|$ over the complete records $z$ that extend $a$ by the triangle inequality over all labels except $x_{j+1}$. At fixed values of these labels the probability of $a$ depends on $x_1,\dots,x_p$ alone, and $x_{j+1}$ enters through the sign $(-1)^{x_{j+1}}$ and the states of the qubits $j+1$ and $j+2$ only.

The POVM of qubit $j+1$ is fixed by $a$ and is therefore independent of $x_j$, and we write its effects as in Lemma~\ref{lem:qubit}, with $\bm o=\bm o_{x_j}$ and with $\bm r_s$ the Bloch vector of $\tau_{j+1}$ for $x_{j+1}=s$, so that the outcome $u$ has the probability $\frac12w_u(1+\tau_{u,s})$. All outcomes other than $u$ distinguish the two values of $x_{j+1}$ only through qubit $j+2$, on whose two possible states $\sigma_0$ and $\sigma_1$ the rest of the readout acts as a POVM once the states of the other qubits are fixed. By the Helstrom bound~\cite{Helstrom1976}, with the weights $\alpha_s=p_{j+1}(s)\frac12w_u(1+\tau_{u,s})$ the conditional contribution for fixed $a$ and $u$, including the probability of $u$, is at most
\begin{equation}
\|\alpha_0\sigma_0-\alpha_1\sigma_1\|_1=\max\{|\alpha_0-\alpha_1|,\,|\alpha_0\bm R_0-\alpha_1\bm R_1|\}\le\big(\alpha_0^2+\alpha_1^2+2\kappa\,\alpha_0\alpha_1\big)^{1/2},
\label{eq:chain-helstrom}
\end{equation}
where $\bm R_s$ is the Bloch vector of $\sigma_s$ and we used $|\bm R_s|\le1$ and $-\bm R_0\cdot\bm R_1\le\kappa$, which holds because the ideal vectors of $\sigma_0$ and $\sigma_1$ are orthogonal. By Jensen's inequality with the weights $\frac12w_u$ and by Eq.~\eqref{eq:qubit-moments}, whose first relation removes every term linear in $\tau_{u,s}$, the sum of the right-hand side over $u$ is at most
\begin{equation}
\Big(Q_{j+1}\big[1+(y_{x_j}+\varrho)^2\big]+\kappa(1-Q_{j+1})(1+2\varrho^2)\Big)^{1/2},
\label{eq:chain-u}
\end{equation}
where $y_{x_j}=(\bm o_{x_j}^{\mathsf T}\mathsf M\bm o_{x_j})^{1/2}$ and $2p_{j+1}(0)p_{j+1}(1)=1-Q_{j+1}$. Since $y_0^2+y_1^2\le\tr\mathsf M\le1$, we have $\sum_{x_j}(y_{x_j}+\varrho)^2\le a$, and the Cauchy-Schwarz inequality over the two values of $x_j$ bounds the average of Eq.~\eqref{eq:chain-u} with the weights $p_j(x_j)$ by $B_j$. If $j+1=m$, no qubit $j+2$ exists, the records that share $a$ and $u$ contribute $|\alpha_0-\alpha_1|$, and the same two steps give $(4\eta_m^2+(y_{x_{m-1}}+\varrho)^2)^{1/2}$ for the sum over $u$ and $B_{\rm last}$ for the average over $x_{m-1}$. These bounds hold for every first broken record, the probabilities of the first broken records sum to one, and without feed-forward the only layer contains all qubits, which gives $j+1=m$.

For the ideal source with uniform labels and $m\ge3$, read qubits $1,\dots,m-2$ in order, starting in $Z$ and using the preceding outcome to set each basis. In the layer of qubit $m-2$ measure $m-1$ along $(\hat z+\hat x)/\sqrt2$. For either basis the outcome $u=\pm1$ leaves probabilities $(1\pm t)/2$ for $x_{m-1}=0,1$, where $t=u/\sqrt2$. The last measurement along $(1+t)\hat z-(1-t)\hat x$ gives $x_{m-1}\oplus x_m$ with bias $\sqrt{(1+t^2)/2}=\sqrt3/2$. The earlier parity factors are known. With $m-1$ rounds, using the preceding outcome to select each basis up to qubit $m$ gives perfect readout. For independent chains the parity operator is $\bigotimes_j\tilde A_h^{(j)}$, so the bounds multiply by Proposition~\ref{prop:product}. The perfect readouts run in parallel.
\end{proof}

For $m=2$ the optimal biases in zero and one round are $1/\sqrt2$ and $1$. For the three-qubit basis of Croke and Barnett~\cite{Croke2017} split between three parties, zero, one and two rounds give $1/\sqrt2$, $\sqrt3/2$ and $1$ for the parity of the last two labels. Measuring the last qubit alone attains the zero-round bound along $(\hat z+\hat x)/\sqrt2$ for $m=2$ and $(\hat z-\hat x)/\sqrt2$ for $m=3$. In either case the success probability is $\cos^2(\pi/8)$. For longer chains the values in Table~\ref{tab:chain} for zero rounds are lower bounds.

For the ideal source there is no term of first order in the coin biases in $B_j$ or $B_{\rm last}$. For uniform labels and $m\ge3$ the pre-registered bound before capping at one is
\begin{equation}
\beta(\varrho)=\tfrac12\big(2+(1+\sqrt2\varrho)^2+2\varrho(2+\varrho)(1+2\varrho^2)\big)^{1/2},
\label{eq:beta-rho}
\end{equation}
which rises from $\sqrt3/2$ to $0.886$, $0.915$ and $0.966$ at $\varrho=0.02$, $0.05$ and $0.1$. For a three-qubit chain a numerical search over single-pass readouts with one round and product sources gave $0.877$, $0.893$ and $0.916$, respectively.

These values can also be obtained explicitly. Write $\bm n(t)=\hat z\cos t+\hat x\sin t$ and $\theta=2\arcsin(\varrho/2)$. For the two bases of qubit 2 use the axes $\bm n(\theta)$ and $\bm n(\pi/2-\theta)$, and for qubit 3 use $\bm n(-\theta)$ and $\bm n(\pi/2+\theta)$. Every displaced eigenstate has Bloch-vector distance $\varrho$ from its ideal value. Measuring qubit 2 along $\bm n(\pi/4)$ gives the same bias $y=\cos(\pi/4-\theta)$ for $x_2$ in either basis. Given outcome $u=\pm1$, the weights for $x_2=0,1$ are $p_\pm=(1\pm uy)/2$. Measuring qubit 3 along $p_+\bm n(-\theta)-p_-\bm n(\pi/2+\theta)$ gives the parity with bias
\[
\sqrt{\tfrac12[1+y^2+(1-y^2)\sin(2\theta)]}.
\]
Equation~\eqref{eq:beta-rho} bounds the projections separately and uses $\kappa$ to bound the negative scalar product on the following qubit. Fixing the source first retains the relative signs of the projections.

The same steps bound the bias for a product source whose Bloch vectors are known, whatever their distance from the ideal ones. For a qubit $j+1$ measured before the outcome on $j$ is available (a blind qubit) we write $p_s=p_{j+1}(s)$, $\bm r_s$ for the Bloch vector of $\tau_{j+1}$ at the labels $x_j$ and $x_{j+1}=s$, and $\bm R_s$ for that of $\tau_{j+2}$ at $x_{j+1}=s$ and $x_{j+2}$. Since Eq.~\eqref{eq:chain-helstrom} holds with $-\bm R_0\cdot\bm R_1$ in the place of $\kappa$, Jensen's inequality over $u$ and $x_{j+2}$ and the first relation of Eq.~\eqref{eq:qubit-moments} bound the contribution of a value of $x_j$ by the square root of $p_0^2(1+\bm r_0^{\mathsf T}\mathsf M\bm r_0)+p_1^2(1+\bm r_1^{\mathsf T}\mathsf M\bm r_1)+2\bar c\,p_0p_1(1+\bm r_0^{\mathsf T}\mathsf M\bm r_1)$ with $\bar c=-\sum_{x_{j+2}}p_{j+2}(x_{j+2})\,\bm R_0\cdot\bm R_1$. The Cauchy-Schwarz inequality over the two values of $x_j$ then gives, because $\mathsf M$ is positive semidefinite with $\tr\mathsf M\le1$,
\begin{equation}
B_j^2=Q_j\big[2(p_0^2+p_1^2+2\bar c\,p_0p_1)+\lambda_+(\mathsf G_j)\big],\qquad
\mathsf G_j=\sum_{x_j}\big[p_0^2\,\bm r_0\bm r_0^{\mathsf T}+p_1^2\,\bm r_1\bm r_1^{\mathsf T}+\bar c\,p_0p_1(\bm r_0\bm r_1^{\mathsf T}+\bm r_1\bm r_0^{\mathsf T})\big],
\label{eq:chain-source}
\end{equation}
where $\lambda_+$ denotes the largest eigenvalue of a symmetric matrix if this eigenvalue is positive and zero otherwise. For the last qubit the same steps give $B_{\rm last}^2=Q_{m-1}\big[2(p_0-p_1)^2+\lambda_+\big(\sum_{x_{m-1}}\bm v\bm v^{\mathsf T}\big)\big]$ with $\bm v=p_0\bm r_0-p_1\bm r_1$ and $p_s=p_m(s)$. The bound on the bias is $\min\{1,\max(B_1,\dots,B_{m-2},B_{\rm last})\}$, taking the nonnegative square roots and retaining only $B_{\rm last}$ for $m=2$. For the ideal source we recover Theorem~\ref{thm:chain} since $\bar c=0$ and $\mathsf G_j=Q_{j+1}(\hat z\hat z^{\mathsf T}+\hat x\hat x^{\mathsf T})$.

\begin{corollary}[Product sources with bounded errors]\label{cor:sharp}
For a product source as in Theorem~\ref{thm:chain} put $\theta=2\arcsin(\varrho/2)$ and $C=\sin(2\theta)$. Suppose $m\ge3$, $\varrho\le0.2$ and $|\eta_i|\le0.05$ for $2\le i\le m-1$. With at most $m-2$ rounds the single-pass bias is bounded by $\min\{1,\max(D_1,\ldots,D_{m-2},D_{\rm last})\}$, where
\begin{equation}
D_j=\sqrt{Q_j\big[(3+C^2)Q_{j+1}+C(1-C)\big]},\qquad
D_{\rm last}=\sqrt{Q_{m-1}\big[1+C+8\eta_m^2\big]} .
\label{eq:sharp}
\end{equation}
Without feed-forward $D_{\rm last}$ alone suffices for all $m\ge2$, $\varrho\le1/2$ and arbitrary coin biases. For $m\ge3$, $\varrho\le0.2$ and uniform labels the maximum over the allowed sources and single-pass readouts with at most $m-2$ rounds is $\tfrac12\sqrt{3+2C-C^2}$.
\end{corollary}

\begin{proof}
Let $\bm r,\bm s$ be Bloch vectors within $\varrho\le1/2$ of orthogonal unit vectors $\bm e,\bm f$, respectively. We first show that $|\bm r\cdot\bm s|\le C$. Change the signs of $\bm s,\bm f$ together if needed so that $\bm r\cdot\bm s\ge0$. With $a=|\bm r+\bm s|/2$ and $b=|\bm r-\bm s|/2$, the parallelogram identity applied to the vectors and to their displacements gives
\[
a^2+b^2\le1,\qquad
(a-1/\sqrt2)^2+(b-1/\sqrt2)^2\le\varrho^2 .
\]
Indeed, $|a-1/\sqrt2|\le|(\bm r-\bm e)+(\bm s-\bm f)|/2$, and similarly for $b$ with the minus sign. Write $u=(a+b)/\sqrt2$ and $v=(a-b)/\sqrt2$. Then $u,v\ge0$ and
\[
\bm r\cdot\bm s=2uv\le2u\min\big\{\sqrt{1-u^2},\sqrt{\varrho^2-(1-u)^2}\big\}.
\]
Up to $u_0=1-\varrho^2/2$ the second branch increases. Above $u_0$ the first decreases since $u_0>1/\sqrt2$. At $u_0$ both give $2\varrho(1-\varrho^2/2)\sqrt{1-\varrho^2/4}=C$. The largest eigenvalue of the Gram matrix of $\bm r,\bm s$ is therefore at most $1+C$. For any unit vector $\bm n$,
\begin{equation}
(\bm n\cdot\bm r)^2+(\bm n\cdot\bm s)^2\le1+C .
\label{eq:projection}
\end{equation}
For the last qubit, $\bm v=p_0\bm r_0-p_1\bm r_1$ is a convex combination of two Bloch vectors within $\varrho$ of the same ideal axis. Applying Eq.~\eqref{eq:projection} to the two values of $\bm v$ in the last-qubit bound following Eq.~\eqref{eq:chain-source} gives $D_{\rm last}$.

For an interior qubit $j+1$ write $\bm r_{as}$ for its Bloch vector at $x_j=a$, $x_{j+1}=s$, and $Q=p_0^2+p_1^2=Q_{j+1}$. The following qubit gives $\bar c\le C$ by the scalar product bound. In Eq.~\eqref{eq:chain-source} we may replace $\bar c$ by $C$ before maximising over $|\bm n|\le1$ since its coefficient inside the bracket at fixed $\bm n$ is
\[
2p_0p_1\left[2+\sum_{a=0}^1(\bm n\cdot\bm r_{a0})(\bm n\cdot\bm r_{a1})\right]\ge0 .
\]
For $|\bm n|=1$ put $s_a=\bm n\cdot\bm r_{a0}$, $t_a=-\bm n\cdot\bm r_{a1}$ and $L=Q-C(1-Q)$. At $C$ the quadratic form of $\mathsf G_j$ is $J_0+J_1$ with
\[
J_a=p_0^2s_a^2+p_1^2t_a^2-2Cp_0p_1s_at_a .
\]
Let $M_a$ be the largest absolute projection on $\bm n$ of a Bloch vector within $\varrho$ of $\bm o_a$. Applying Eq.~\eqref{eq:projection} to the two maximisers gives $M_0^2+M_1^2\le1+C$.

If $|\bm n\cdot\bm o_a|\ge\varrho$, both $s_a,t_a$ lie in $[0,M_a]$ after a common sign change if necessary. The convex quadratic $J_a$ takes its maximum on this square at a corner. Since $2C\le0.8<0.45/0.55\le\min(p_0,p_1)/\max(p_0,p_1)$, we have $L\ge\max(p_0^2,p_1^2)$ and $J_a\le L M_a^2$.

If $|\bm n\cdot\bm o_a|<\varrho$ the signs may differ, but both absolute projections are at most $2\varrho$. Hence
\[
J_a\le4\varrho^2[Q+C(1-Q)]\le C L .
\]
For the second inequality use $Q\ge1/2$ and $4\varrho^2\le C(1-C)/(1+C)$, which follows from $1.9\varrho\le C\le0.4$ for $\varrho\le0.2$. In this case the other axis contributes at most $L$. Thus $J_0+J_1\le(1+C)L$ in either case. Substitution into Eq.~\eqref{eq:chain-source} gives
\[
B_j^2\le Q_j\big\{2[Q+C(1-Q)]+(1+C)[Q-C(1-Q)]\big\}=D_j^2 .
\]

For uniform labels $D_j^2=(3+2C-C^2)/4$ exceeds $D_{\rm last}^2=(1+C)/2$. Read the first $m-2$ ideal qubits in order. Use the tilted construction above on the last two, measuring qubit $m-1$ in the same layer as $m-2$. As $y^2=\cos^2(\pi/4-\theta)=(1+C)/2$, its squared parity bias is $[1+y^2+(1-y^2)C]/2=D_j^2$. The prefix supplies the other parity factors.
\end{proof}

\section{Arbitrary local operations}\label{sm:local}

Four qubits suffice to exceed the single-pass bound $\sqrt3/2$ with two rounds. Write $A(t)=Z\cos t+X\sin t$, with angles in radians. In the first layer we measure qubit 1 in $Z$ and apply to qubit 2 the weak instrument
\[
K_d=\sqrt{\tfrac12\big(\one+0.306\,d A(\pi/4)\big)},\qquad d=\pm1 .
\]
In the second layer we measure qubits 2 and 3 along $A(t_2)$ and $A(t_3)$, respectively, with
\[
t_2=\begin{cases}0.0582&x_1=0,\\ \pi/2-0.0582&x_1=1,\end{cases}
\qquad
t_3=\begin{cases}-0.1697&d=+1,\\ -\pi/2+0.1697&d=-1.\end{cases}
\]
Let $a=(x_1,d,b,c)$, where $b,c=\pm1$ are the second-layer outcomes. Put $E_a=K_d^\dagger(\one+b A(t_2))K_d/2$ and $F_a=(\one+c A(t_3))/2$. For the ideal source with uniform labels the unnormalised difference on qubit 4 is
\[
D_a=\frac1{16}\sum_{x_2,x_3,x_4}(-1)^{x_2+x_3+x_4}
\tr(E_a\tau_2)\tr(F_a\tau_3)\,\tau_4 .
\]
Measuring $\sign D_a$ in the last layer gives $\sum_a\|D_a\|_1=0.869752107222\ldots$. We only need the lower bound $0.8697$. For a longer chain we first read $m-4$ qubits in order and use the basis specified by the last of these outcomes for the first qubit of the four-qubit protocol. The known prefix and this first outcome supply the remaining parity factors.

\begin{proposition}[One round under local operations]\label{prop:local}
Let the source of a chain of $m\ge3$ qubits be ideal. Every protocol of local operations with two layers and every guess $g$ satisfy
\begin{equation}
\E[(-1)^hg]\le\beta_2+2|\eta_m|(1-\beta_2),\qquad\beta_2=\min\{1,(3Q_{m-2}Q_{m-1})^{1/2}\},
\label{eq:local-bound}
\end{equation}
which is $\sqrt3/2$ for uniform labels, and the same bound holds for the last label $x_m$ in place of $h$. For $k$ chains with independent labels the bias for the parity of their hidden bits is at most the product of these bounds.
\end{proposition}

\begin{proof}[Proof of Proposition~\ref{prop:local}]\label{proof:prop:local}
Suppose first that $x_m$ is uniform. Condition on $x_1,\dots,x_{m-3}$ and use the triangle inequality over these labels. The first $m-3$ qubits now carry no information on the remaining labels and their operations can be simulated by shared randomness. Call the last three labels $x,y,b$. The first of these three states depends on $x$, the next is $\ket y$ in $B_x$ and the last is $\ket b$ in $B_y$. Summing the last state over $b$ with the signed weights $(-1)^b/2$ gives $O_y/2$, with $O_0=Z$ and $O_1=X$.

Let $a=(a_1,a_2,a_3)$ and $c=(c_1,c_2,c_3)$ be the outcomes of the two layers. For fixed $a$ the composite effects on the first two qubits give probabilities $P_1(a_1,c_1|x)$ and $P_2(a_2,c_2|x,y)$. Summing over $c_1,c_2$ leaves the first-layer probabilities $P_1(a_1|x)$ and $P_2(a_2|x,y)$, independently of the choice of second layer. For fixed $a_1,a_2$ the composite effects $\frac12w_v(\one+\bm n_v\cdot\bm\sigma)$ on the last qubit, indexed by $v=(a_3,c_3)$, form a POVM since its first instrument is independent of $a_1,a_2$. The triangle inequality over $x,y$ removes the signs depending on these labels. At fixed $x,a_1,a_2$, apart from the factor $P_1(a_1|x)$, the contribution of $v$ is at most
\begin{equation}
\frac{w_v}2\sum_yp(y)\,P_2(a_2|x,y)\,|\bm n_v\cdot\bm o_y|\le\frac{w_v}2\Big(\sum_yp(y)^2P_2(a_2|x,y)^2\Big)^{1/2},
\label{eq:local-l}
\end{equation}
since $(\bm n_v\cdot\bm o_0)^2+(\bm n_v\cdot\bm o_1)^2\le1$. The weights $\frac12w_v$ sum to one, and the sum over $a_1$ removes the first qubit. With the first-layer effects $\frac12w_u(\one+\bm n_u\cdot\bm\sigma)$ of the middle qubit and $t_u=\bm n_u\cdot\bm o_x$ we have $P_2(u|x,y)=\frac12w_u(1+(-1)^yt_u)$, and Jensen's inequality with the weights $\frac12w_u$ gives
\begin{equation}
\sum_u\frac{w_u}2\Big(\sum_yp(y)^2(1+(-1)^yt_u)^2\Big)^{1/2}\le\Big(Q_{m-1}\big(1+\textstyle\sum_u\frac{w_u}2t_u^2\big)\Big)^{1/2},
\label{eq:local-m}
\end{equation}
because $\sum_uw_u\bm n_u=0$ removes the term linear in $t_u$. The sums of $\frac12w_ut_u^2$ for the two values of $x$ add up to at most one by Lemma~\ref{lem:qubit}, so the Cauchy-Schwarz inequality over $x$ gives $(3Q_{m-2}Q_{m-1})^{1/2}$ for every guess. For the last label alone, the sign is $(-1)^b$ and the same calculation applies, since we have already removed all earlier parity signs.

If $x_m$ has the bias $\eta_m$, let $\mu_b$ be the mean of $g$ times the remaining sign for $x_m=b$. Then $\omega=\frac12(\mu_0-\mu_1)$ obeys $|\omega|\le\beta_2$ by the uniform case for the guesses $g$ and $-g$, the mean of $(-1)^hg$ is $\omega-\eta_m(\mu_0+\mu_1)$, and $|\mu_0+\mu_1|\le2-2|\omega|$ gives Eq.~\eqref{eq:local-bound}, whose right-hand side is nondecreasing in $\beta_2$. The supremum of $\sum_z|\tr(M_z\tilde A_h)|$ is the largest such mean over all guesses, so Proposition~\ref{prop:product} gives the product for $k$ chains.
\end{proof}

\begin{corollary}[One round with preparation errors]\label{cor:sharp-local}
For a three-qubit product source as in Corollary~\ref{cor:sharp}, suppose $\varrho\le0.2$ and $|\eta_2|\le0.05$. Put $b=\min\{1,D_1\}$. With at most one round of arbitrary local operations the bias is bounded by
\begin{equation}
b+2|\eta_3|(1-b).
\label{eq:sharp-local}
\end{equation}
For uniform labels the maximum over the allowed sources and readouts equals $\tfrac12\sqrt{3+2C-C^2}$.
\end{corollary}

\begin{proof}
First take $x_3$ uniform. For the last Bloch vector $\bm R_{sd}$ at $x_2=s,x_3=d$, put $\bm v_s=(\bm R_{s0}-\bm R_{s1})/2$. The signed average of the two states is $\bm v_s\cdot\bm\sigma/2$. Each $\bm v_s$ lies in the unit ball within $\varrho$ of $\bm o_s$, so $|\bm v_0\cdot\bm v_1|\le C$.

At fixed $x_1=a$ and first-layer outcome $u$ on the middle qubit write $q_s=p_sP_2(u|a,s)$ with $p_s=P(x_2=s)$. As in Proposition~\ref{prop:local}, take the triangle inequality over $a,s$ and sum over the second-layer outcomes on qubits 1 and 2. The last qubit has a composite POVM for each fixed pair of first-layer outcomes on qubits 1 and 2. For every Bloch vector $\bm n$ of this POVM the sum in Eq.~\eqref{eq:local-l}, before the trace weight, is bounded by
\[
\sum_s q_s|\bm n\cdot\bm v_s|\le\max_{\pm}|q_0\bm v_0\pm q_1\bm v_1|
\le\sqrt{q_0^2+q_1^2+2Cq_0q_1}.
\]
The trace weights divided by two sum to one. This bound is independent of the first qubit's outcome, whose probabilities also sum to one. With $P_2(u|a,s)=w_u(1+\bm n_u\cdot\bm r_{as})/2$, Jensen's inequality over $u$ and Cauchy-Schwarz over $a$ give precisely Eq.~\eqref{eq:chain-source} with $\bar c=C$ and $j=1$. Corollary~\ref{cor:sharp} bounds it by $D_1$. For uniform labels the single-pass construction attains the bound. A biased last label is a mixture of the uniform label with weight $1-2|\eta_3|$ and a fixed label with weight $2|\eta_3|$. Bounding the latter bias by one gives Eq.~\eqref{eq:sharp-local}.
\end{proof}

\begin{proposition}[Error-free reading]\label{prop:errorfree}
Let the labels of the ideal chain have biases $|\eta_i|<\frac12$. Every protocol of local operations with countably many records that reads $h$ without error has at least $m$ layers.
\end{proposition}

\begin{proof}[Proof of Proposition~\ref{prop:errorfree}]\label{proof:prop:errorfree}
We call a string $x$ of labels compatible with a complete record $z$ if every $\tr(F^{(i)}_z\tau_i)$ is positive for the states $\tau_i$ of this string, and we consider the records that have at least one compatible string. A nonzero effect on a qubit gives the probability zero to a pure state only if it is proportional to the projector onto the orthogonal state. The effect $F^{(i)}_z$ of a qubit $i\ge2$ therefore excludes at most one of the four eigenstates of $Z$ and $X$, that is at most one pair of values of $(x_{i-1},x_i)$, and $F^{(1)}_z$ excludes at most one value of $x_1$. Since the protocol never errs, all strings compatible with $z$ have the same $h$. A compatible string whose value of $x_{m-1}$ left both values of $x_m$ open to qubit $m$ would stay compatible when $x_m$ is flipped, which changes $h$. Qubit $m$ therefore excludes one pair for every value of $x_{m-1}$ that occurs in a compatible string, and since it excludes at most one pair, all compatible strings agree in $x_{m-1}$ and in $x_m$.

Suppose now that all compatible strings have $x_i=b_i$ for some $i\le m-1$. Every beginning $x_1,\dots,x_{i-1}$ that the qubits $1,\dots,i-1$ admit, followed by $x_i=1-b_i$, can be completed to a string that the qubits $i+1,\dots,m$ admit, because each of them excludes at most one pair. Qubit $i$ must therefore exclude the pair $(x_{i-1},1-b_i)$ for every admitted value of $x_{i-1}$, which is possible for one value $b_{i-1}$ only, and for $i=1$ it must exclude $x_1=1-b_1$. By induction down the chain exactly one string $b$ is compatible with $z$, the effect $F^{(1)}_z$ is proportional to the projector onto $\ket{b_1}$ of the basis $Z$, and every $F^{(i)}_z$ with $i\ge2$ is proportional to the projector onto $\ket{b_i}$ of the basis $B_{b_{i-1}}$.

Along a record $z$ let $\ell_i$ be the first layer after which the composite Kraus operator $L$ of qubit $i$ has an effect $L^\dagger L$ that is not proportional to $\one$, which exists because the final effect has rank one, and let $a$ be the part of $z$ before this layer. Fix $i\ge2$. For a string $x$ let $p_a(x)$ be the probability of the record $a$ on the qubits other than $i$. The later operations are complete, so the sum of $F^{(i)}_{z'}$ over all complete records $z'$ that continue $a$ and $L$, weighted with the probabilities of $z'$ on the other qubits, equals $p_a(x)L^\dagger L$. For a nonzero effect with positive weight, either $x$ is compatible with $z'$, so that $F^{(i)}_{z'}$ is proportional to the projector onto the state $\ket{x_i}$ of the basis $B_{x_{i-1}}$ by the first part, or $F^{(i)}_{z'}$ gives this state the probability zero and is proportional to the projector onto the other state of the same basis.

For every $x$ with $p_a(x)>0$, $L^\dagger L$ is diagonal in $B_{x_{i-1}}$. An operator diagonal in both $Z$ and $X$ would be proportional to $\one$. All strings with $p_a(x)>0$ must therefore agree in $x_{i-1}$. The label $x_{i-1}$ enters $p_a(x)$ through the effect of qubit $i-1$ before layer $\ell_i$ alone, because the state of qubit $i$ is left out, and $p_a$ is positive for the string compatible with $z$. If the effect were proportional to $\one$, flipping $x_{i-1}$ would leave $p_a(x)$ unchanged. Hence $\ell_{i-1}<\ell_i$ for $i\ge2$ and $\ell_m\ge m$.
\end{proof}

\begin{lemma}[Attainment]\label{lem:attain}
For every Hermitian operator $A$ on $n$ qubits and every $t$ the supremum $V^{\rm loc}_t(A)$ is attained by a protocol with finitely many outcomes, and $|V^{\rm loc}_t(A)-V^{\rm loc}_t(B)|\le\|A-B\|_1$.
\end{lemma}

\begin{proof}[Proof of Lemma~\ref{lem:attain}]\label{proof:lem:attain}
The value of the best continuation after a first layer with the Kraus operators $K_a=\bigotimes_iK^{(i)}_{a_i}$ is $V^{\rm loc}_{t-1}(K_aAK_a^\dagger)$, so $V^{\rm loc}_t(A)$ is the supremum of $\sum_aV^{\rm loc}_{t-1}(K_aAK_a^\dagger)$ over the first layers, with $V^{\rm loc}_0(A)=|\tr A|$. A Kraus operator into a larger space is an isometry times an operator on the qubit, and the later layers can undo the isometry, so we take every $K^{(i)}_{a_i}$ on $\mathbb C^2$. Suppose that $V^{\rm loc}_{t-1}$ is attained and obeys the Lipschitz bound, which holds for $t-1=0$, and note that $V^{\rm loc}_{t-1}(\lambda A)=\lambda V^{\rm loc}_{t-1}(A)$ for $\lambda\ge0$. Since $\sum_a\|K_aXK_a^\dagger\|_1\le\|X\|_1$ for every Hermitian $X$, each first layer gives a function of $A$ with the same Lipschitz bound, and so does their supremum.

An instrument on qubit $i$ is a positive measure $\mu_i$ of total mass two on the compact set $S$ of the operators with $\tr K^\dagger K=1$, subject to $\int K^\dagger K\,d\mu_i=\one$, and the value of a first layer is the integral of the continuous function $V^{\rm loc}_{t-1}((\bigotimes_iK_i)A(\bigotimes_iK_i)^\dagger)$ over the product of these measures. The measures that obey the constraint form a weak-$*$ compact convex set. On the $n$-fold product of this set the integral is continuous, because the Stone-Weierstrass theorem approximates the integrand uniformly by sums of products of continuous functions of one $K_i$ each, so it attains its maximum. At fixed measures of the other qubits the integral is linear in $\mu_i$, so a maximiser can be chosen at an extreme point of the constraint set, which is a measure on at most four points because the constraint fixes four real moments~\cite{Winkler1988}. Choosing an extreme maximiser for each qubit in turn leaves a finite first layer. There are then only finitely many continuations to choose, each attained with finite outcomes by induction.
\end{proof}

\begin{theorem}[Hierarchy under local operations]\label{thm:local}
Let $c_m$ be the largest bias for the hidden bit of the ideal chain of $m$ qubits with uniform labels over the protocols of local operations with $m-1$ layers. Then $c_m<1$ for every $m\ge2$, with $c_2=1/\sqrt2$, $c_3=\sqrt3/2$ and $c_4\ge0.8697$, and for $k$ chains the largest bias of these protocols for the parity of the hidden bits is $c_m^k$, whereas $m$ layers read it without error.
\end{theorem}

\begin{proof}[Proof of Theorem~\ref{thm:local}]\label{proof:thm:local}
By Lemma~\ref{lem:attain} a protocol with $m-1$ layers attains $c_m=V^{\rm loc}_{m-1}(\tilde A_h)$. Its bias is $\sum_z|P(z,h=0)-P(z,h=1)|$, which equals one only if no record occurs for both values of $h$, that is if the protocol never errs, and Proposition~\ref{prop:errorfree} excludes this. A single layer of local operations is a POVM on every qubit, so $c_2=1/\sqrt2$ by Theorem~\ref{thm:chain}, Proposition~\ref{prop:local} with the readout of Theorem~\ref{thm:chain} gives $c_3=\sqrt3/2$, and the protocol above gives the bound on $c_4$. Proposition~\ref{prop:product} gives $c_m^k$ for $k$ chains.
\end{proof}

For $m\ge4$ the exact values of $c_m$ are unknown. We can read the first qubit in one layer, use its outcome to set the basis of the next qubit and apply a protocol for the shorter chain. Including the second label in the parity requires knowing it. In the shorter protocol its first qubit can always be measured in the specified basis, since the possible states are orthogonal and any subsequent local operations on it can be simulated from the label. Thus $c_m\ge c_{m-1}$ and $0.8697\le c_m<1$ for $m\ge4$. Whether the gap from one is uniform in $m$ remains open.

\section{Longer chains and related bounds}\label{sm:weak}

\begin{table}[b]
\caption{\label{tab:chain}Achieved biases for the parity of an ideal chain with uniform labels. The search used projective measurements for each fixed assignment to $w+1$ layers. The entries are rounded lower bounds on the optimal bias. Theorem~\ref{thm:chain} gives equality for $w=m-2,m-1$.}
\begin{ruledtabular}
\begin{tabular}{@{}cccccc@{}}
$m$ & $w=0$ & $w=1$ & $w=2$ & $w=3$ & $w=4$\\ \hline
2 & 0.7071 & 1 & & & \\
3 & 0.7071 & 0.8660 & 1 & & \\
4 & 0.5000 & 0.8660 & 0.8660 & 1 & \\
5 & 0.5000 & 0.7500 & 0.8660 & 0.8660 & 1\\
\end{tabular}
\end{ruledtabular}
\end{table}

The values in Table~\ref{tab:chain} can be obtained without a numerical search. With no feed-forward the fixed measurement of Sec.~\ref{sm:layout} gives $2^{-\lfloor m/2\rfloor/2}$. For four qubits and one round, read qubits 1 and 2 in order while measuring qubits 3 and 4 by the last two measurements of Theorem~\ref{thm:chain}. The measurement on qubit 3 has the same statistics in either preparation basis, so the parity $x_3\oplus x_4$ has bias $\sqrt3/2$ independently of $x_2$. For five qubits and one round apply this pair of measurements to $(2,3)$ and $(4,5)$ in parallel. The two parity guesses give bias $3/4$ for $h$. With two rounds one can instead read the first three qubits in order while applying the pair of measurements to $(4,5)$.

For six qubits and two rounds we obtained $\sqrt{5/8}\simeq0.791$. Read the first three qubits in order. In parallel measure qubit 4 along $(\hat z+\hat x)/\sqrt2$ and put $t=u/\sqrt2$ for outcome $u=\pm1$. With $p=(1+t)/2$ measure qubit 5 along $p\hat z-(1-p)\hat x$, of length $L=\sqrt3/2$ before normalisation. Given its outcome $v=\pm1$, the signed weights for $x_5=b$, including the parity of $x_4,x_5$, are $s_b=((-1)^bt+vL)/2$. The last measurement along $s_0\hat z+s_1\hat x$ gives bias $\sqrt{s_0^2+s_1^2}=\sqrt{5/8}$. All entries in the table are consistent with an upper bound $(\sqrt3/2)^{\lceil m/(w+1)\rceil-1}$, attained there for $w\ge1$. This is a conjecture for general $m,w$. It would imply vanishing bias for $w=o(m)$.

For $x_m$ alone the search gave $0.7071$, $0.8660$, $0.9354$ and $0.9682$ for $w=0,\dots,3$ and $w+2\le m\le5$. For any $m\ge w+2$ start at qubit $m-w$ along $(\hat z+\hat x)/\sqrt2$, giving bias $1/\sqrt2$. Given posterior probabilities $p,1-p$ for the preceding label, measure along $p\hat z+(1-p)\hat x$. The squared bias changes from $(2p-1)^2$ to $p^2+(1-p)^2=[1+(2p-1)^2]/2$ for either outcome. Each round halves the deficit of the squared bias from one, giving bias $\sqrt{1-2^{-(w+1)}}$ after $w$ rounds. For the parity, Theorem~\ref{thm:chain} bounds the single-pass bias by $\sqrt3/2$ throughout this range.

Bipartite discrimination can require many rounds even for product states~\cite{XinDuan2008,Bhunia2023}, and each additional round enlarges the class of LOCC protocols~\cite{Chitambar2014}. In random-party entanglement distillation from a W state the optimal success probability approaches one with a deficit of order $1/r$ after $r$ rounds~\cite{Chitambar2011,LiuGeorgeChitambar2023}. For each $r\ge1$, Chitambar and Hsieh constructed a bipartite mixed state that can be converted to pure entanglement with certainty in $r$ rounds but no fewer~\cite{ChitambarHsieh2017}. A protocol with $r-1$ rounds achieves probability $1/2$. They proved optimality of this probability for the classical counterpart and left the quantum optimum open.

Lancien's one-round class uses one-way classical communication between two parties~\cite{Lancien2016}. In Theorems~\ref{thm:chain} and~\ref{thm:local} every party holds one qubit and the parties broadcast simultaneously. The two-qubit chain uses the product basis of Groisman and Vaidman~\cite{Groisman2001}. Each link is a locking state in which one bit specifies the basis of another~\cite{DiVincenzo2004}.

In pointer jumping the number of messages can change how much information must be sent~\cite{Klauck2007}. With no limit on message length all entries can be sent in one round. A related distinction occurs for parallel quantum queries. At fixed $r\ge2$ the $2r$-fold Forrelation problem on $n$ bits admits an $r$-round algorithm using one quantum query per round with advantage $2^{-10r}$. With one fewer round the number of parallel queries required for the same advantage grows at least as $n^{1/r^2}$ up to logarithmic factors~\cite{Girish2024}. The chain bounds hold for any amount of classical communication.

\section{The coin-randomised test}\label{sm:test}

We measure $km$ coins prepared in $\ket+$ and use their recorded values $x_{j,l}$ as the labels of the $k$ chains. For the hidden parity $H=\bigoplus_jh_j$ and a guess $g(z)\in\{\pm1\}$ the score is $\hat W=N^{-1}\sum_iX_i$ with $X_i=(-1)^{H_i}g(z_i)$. In the witness circuits $g(z)=\prod_j(-1)^{z_{j,2}\oplus\dots\oplus z_{j,m}}$.

Let $\mathcal F_{i-1}$ contain all previous coin values, measurement records and the classical memory of the readout. Given this history, the current labels and the readout's initial classical information and random seed, the source supplies a product over all chains of sources as in Sec.~\ref{sm:chain} (A1). We allow the single-qubit states to vary with the history within the same error bound $\varrho$. The primary analysis takes $\varrho=0$.

Conditional on $\mathcal F_{i-1}$ the $km$ labels are mutually independent with $P(x_{j,l}=1\mid\mathcal F_{i-1})=\frac12+\eta_{j,l}$ and the same $\eta_{j,l}$ in every shot (A2). The readout has access to the current labels only through the supplied data qubits. Its additional classical information and fresh randomness are jointly independent of these labels given the history (A3). Under (H0) the readout measures each data qubit once and uses at most $m-2$ rounds in every shot. Its strategy can change with the entire history.

\begin{theorem}[Soundness of the feed-forward test]\label{thm:sound-sm}
Let $\beta_j(\bm\eta_j,\varrho)$ be the right-hand side of Eq.~\eqref{eq:chain-bound} for chain $j$, capped at one, with $\varrho\le\frac12$. Under (A1) to (A3) and (H0), $\E[X_i\,|\,\mathcal F_{i-1}]\le\prod_j\beta_j(\bm\eta_j,\varrho)$, and for every $\delta\in(0,1)$
\begin{equation}
\Pr\Big[\hat W>\prod_{j=1}^k\beta_j(\bm c_j,\varrho)+\epsilon_W\Big]\le\delta,\qquad c_{j,l}=\min\{\tfrac12,|\hat\eta_{j,l}|+\epsilon_c\},
\label{eq:rule-sm}
\end{equation}
where $\hat\eta_{j,l}$ is the observed frequency of $x_{j,l}=1$ minus $\frac12$, $\epsilon_W=\sqrt{2\ln(2/\delta)/N}$ and $\epsilon_c=\sqrt{\ln(4km/\delta)/(2N)}$.
\end{theorem}

\begin{proof}[Proof of Theorem~\ref{thm:sound-sm}]\label{proof:thm:sound-sm}
Condition also on the fresh randomness and classical information in (A3). By (A1) and (A2) the conditional mean of $X_i$ for this choice of readout is $\sum_zg(z)\tr(M_z\bigotimes_j\tilde A_h^{(j)})$ for the effects $M_z$ of that readout, with the operators of Eq.~\eqref{eq:chain-A} at the actual biases. Under (H0) Proposition~\ref{prop:product} and Theorem~\ref{thm:chain} bound it by $\prod_j\beta_j(\bm\eta_j,\varrho)$. Averaging over the additional conditioning preserves this bound.

The variables $D_i=X_i-\E[X_i|\mathcal F_{i-1}]$ form a martingale difference sequence, and each $D_i$ lies in an interval of length two whose endpoints are fixed by $\mathcal F_{i-1}$, so the conditional Hoeffding lemma gives $\E[e^{\lambda D_i}|\mathcal F_{i-1}]\le e^{\lambda^2/2}$ and the Azuma-Hoeffding argument~\cite{Hoeffding1963,Azuma1967} gives $\Pr[\sum_iD_i\ge N\epsilon_W]\le e^{-N\epsilon_W^2/2}=\delta/2$. By (A2) the labels $x_{j,l}$ of different shots are independent with the mean $\frac12+\eta_{j,l}$, and Hoeffding's inequality gives $|\eta_{j,l}|\le|\hat\eta_{j,l}|+\epsilon_c$ except with probability at most $2e^{-2N\epsilon_c^2}=\delta/(2km)$ for each of the $km$ coins. Every $\beta_j$ is nondecreasing in each $|\eta_{j,l}|$ for $\varrho\le\frac12$, so a union bound over these events proves Eq.~\eqref{eq:rule-sm}.
\end{proof}

The rejection regions are nested in $\delta$. The infimum $\delta^\ast$ of the levels at which the observed data reject, set to one if no level rejects, is a valid $p$-value. At $N=80\,000$ and $\delta=0.01$ we have $\epsilon_W=0.0115$ and $\epsilon_c$ ranges from $0.0065$ for two coins to $0.0077$ for $36$ coins. The primary rule uses Eq.~\eqref{eq:rule-sm} at $\varrho=0$. Using $B_{\rm last}$ alone, capped at one, tests the hypothesis of no feed-forward. For $m=3$ and the ideal source, Eq.~\eqref{eq:local-bound} instead tests at most one round of arbitrary local operations.

For the true fixed biases, $P(X_i=1\mid\mathcal F_{i-1})\le q=(1+\prod_j\beta_j)/2$. Hence the number of correct guesses is stochastically dominated by a binomial variable with parameters $N,q$, even for a readout with memory. At any fixed level $\delta$, replacing the true biases by $\bm c_j$ can decrease this upper tail only on the coin-estimation failure event, of probability at most $\delta/2$. Comparing the resulting tail with $\delta/2$ and inverting the rule gives the second $p$-value $p_{\rm b}$ in Table~\ref{tab:controls}. We again set it to one if no level rejects.

\subsection{Source and coin tolerances}\label{sm:tolerances}

The pre-registered single-pass tolerance $\varrho^\ast$ is the supremum of the radii $\varrho\in[0,1/2]$ for which Eq.~\eqref{eq:rule-sm} rejects (H0) at $\delta=0.01$. It uses Theorem~\ref{thm:chain}. The pre-registered test for arbitrary local operations on three qubits uses the ideal source of Proposition~\ref{prop:local}.

After the experiment we repeated the calculation with Corollaries~\ref{cor:sharp} and~\ref{cor:sharp-local}. For a stipulated radius $\varrho$ we replace the factor for each chain in Eq.~\eqref{eq:rule-sm} by the capped maximum in Corollary~\ref{cor:sharp} for a single pass, or by Eq.~\eqref{eq:sharp-local} for at most one round of arbitrary local operations on three qubits. In each factor we substitute $c_{j,l}$ for $|\eta_{j,l}|$. We use the bound one for a chain if any interior coin limit exceeds $0.05$. All observed limits at $\delta=0.01$ were below $0.046$.

The bounds are nondecreasing in the absolute biases and in $\varrho$ over the stated ranges. In particular the derivative of $(3+C^2)Q+C(1-C)$ with respect to $C$ is $1-2C(1-Q)\ge0$. Proposition~\ref{prop:product} and the proof of Theorem~\ref{thm:sound-sm} therefore apply at each fixed radius. Denote the suprema of the rejecting radii by $\varrho_{\rm sp}^\ast$ and $\varrho_{\rm loc}^\ast$, respectively, using $[0,0.2]$ for $m\ge3$ and $[0,1/2]$ for $m=2$. These thresholds measure how much error the test can tolerate under the product assumption. They give no estimate of the actual preparation error.

The coin confidence intervals in Eq.~\eqref{eq:rule-sm} estimate fixed biases. A bound on their averages alone would not control the conditional score in each shot. Suppose instead that the labels remain conditionally independent and that $|\eta_{i,j,l}|\le\bar\eta$ in every shot, allowing dependence on the history. For the ideal source, monotonicity gives the pointwise bound $\prod_j\beta_j(\bar\eta\bm 1,0)$, where $\bm 1$ has $m$ entries equal to one. Without estimating the coins we obtain
\[
\Pr\!\left[\hat W>\prod_j\beta_j(\bar\eta\bm 1,0)+\epsilon_W\right]\le\delta/2.
\]
We call the supremum of the rejecting values of $\bar\eta$ at $\delta=0.01$ the bias tolerance $\eta^\ast$. Applying this rule requires a bound on the conditional biases throughout the run.

A calibration of the joint states would allow departures from the product assumption. With the same conditioning as in (A1), suppose the actual states $\rho_{i,x}$ and an admissible product source $\tau_{i,x}$ satisfy
\[
\sum_xp_i(x)\|\rho_{i,x}-\tau_{i,x}\|_1\le d
\]
in each shot, where $x$ denotes all labels and $p_i(x)$ is their conditional distribution. Since $-\one\le\sum_zg(z)M_z\le\one$, the conditional score changes by at most $d$. It suffices to add $d$ to the line in Eq.~\eqref{eq:rule-sm}. If a separate calibration guarantees the required bounds simultaneously except with probability $\alpha$, the total error probability is at most $\delta+\alpha$ by a union bound, provided the test assumptions hold conditional on the calibration. The single-qubit tomography below gives no such bound on the joint states.

\subsection{Sensitivity to the measured Bloch vectors}\label{sm:measured}

For each measured Bloch vector $\hat{\bm r}$ we consider the segment from $\hat{\bm r}/\max(1,|\hat{\bm r}|)$ to $\hat{\bm r}/|\hat{\bm r}|$. All measured vectors were nonzero. This choice allows for a reduction of the estimated length by the tomography measurement. It keeps the measured direction fixed. We maximise the single-chain bound of Eq.~\eqref{eq:chain-source}, including the last-qubit term, over these segments and the coin intervals $[\hat p-\epsilon_c,\hat p+\epsilon_c]\cap[0,1]$ for the observed frequencies $\hat p$.

Before capping, the squared bounds are convex in each length separately. For the blind qubit, $\bm u^{\mathsf T}\mathsf G_j\bm u$ and $\sum_{x_{m-1}}(\bm u\cdot\bm v)^2$ are quadratics in a single length with nonnegative leading coefficient. Taking the maximum over $|\bm u|\le1$ preserves convexity. For a vector of the following qubit, $\bar c$ is affine in its length and the expression at fixed $\bm u$ is affine in $\bar c$.

The same endpoint argument applies to each coin probability. The preceding label enters through the nonnegative convex factor $Q_j$ and the following one through $\bar c$. For the blind label the quadratic form in $(p_0,p_1)$ in Eq.~\eqref{eq:chain-source} at fixed $\bm u$ is positive semidefinite, since $|\bar c|\le1$. The last-qubit expression is a sum of squares. Thus the maximum can be evaluated at the endpoints of all intervals, taking the square root and capping at one afterwards. We multiply the separate maxima for the chains and add $\epsilon_W$ to obtain the measured-source line.

This analysis was not pre-registered. To estimate sampling fluctuations we used $2000$ parametric bootstrap samples (seed $11$). For each label setting and axis entering the bound we drew an independent binomial count with its observed frequency and actual number of shots. We recalculated the maximum over vector lengths and coin intervals in each sample, holding the witness records fixed. The standard deviations describe this sampling model only. Neither the radial intervals nor the bootstrap give simultaneous coverage for the prepared states. They do not account for angular miscalibration, correlated errors or changes between tomography and the witness measurements.

\section{Experimental details}\label{sm:exp}

\subsection{Layout, source and readout}\label{sm:layout}

We used the $156$-qubit Heron processor \texttt{ibm\_\allowbreak pittsburgh}. No two selected qubits, including coins and ancillas, share a direct coupler. The circuits use $\sqrt X$ pulses, virtual $Z$ rotations, measurements and operations conditioned on individual bits, with no programmed two-qubit gate. This specifies the circuit. Residual interactions, errors in the preparation or unintended classical access to the labels cannot be excluded from the circuit diagram.

From the calibration data we assigned each candidate data qubit the cost $e_{\rm m}+2e_{\sqrt X}+3\,\mu{\rm s}/\min(T_2,2T_1)$, where $e_{\rm m}$ and $e_{\sqrt X}$ are the errors of the mid-circuit measurement and the $\sqrt X$ pulse. We selected nonadjacent qubits greedily in order of increasing cost, trying the full coupling map and each colour class of its bipartition separately. For each candidate layout we added mutually nonadjacent coins and ancillas away from the data qubits in increasing order of ordinary measurement error, excluding errors above $0.1$. Of the feasible layouts we chose the one minimising the total data cost plus $0.1$ times the sum of these additional measurement errors. Where ancillas were required, the additional qubits with the lowest mid-circuit measurement errors took this role. For $K$ candidate chains the best $K$ data qubits were assigned to the last position, the next $K$ to the preceding position, and so on.

Two $\sqrt X$ pulses and virtual rotations before, between and after them prepare $\sqrt X_{t_2}\sqrt X_{t_1}\ket0$ with $\sqrt X_t=R_Z(-t)\sqrt XR_Z(t)$. The phases are $t_1=0$, $t_2=\pi-\pi x_1$ for qubit 1 and $t_1=-\pi/2+\pi x_i$, $t_2=\pi/2-(\pi/2)x_{i-1}$ for $i\ge2$. In the ideal circuit these give $\ket{x_1}$ and $\ket{x_i}$ in basis $B_{x_{i-1}}$, respectively. We group the $4m-2$ conditional rotations per chain into $3m-2$ operations, each conditioned on one coin bit. For every label string the rotations on each qubit sum to zero. All subsequent pulses therefore have the same programmed frame.

In the witness circuit we measure qubit 1 in $Z$ and apply a Hadamard gate to qubit $i+1$ if $z_i=1$. A mid-circuit measurement takes $1.38\,\mu$s. The guess for each chain is the parity of $z_2,\dots,z_m$. For the control with one round less ($m\ge3$), we follow the chain up to qubit $m-2$ and measure qubit $m-1$ along $(\hat z+\hat x)/\sqrt2$ in the same layer as $m-2$. Its outcome selects the final axis as in Theorem~\ref{thm:chain}. Only $z_2,\dots,z_{m-2}$ and $z_m$ enter the guess, so for three qubits we use $z_3$ alone. The ideal bias is $(\sqrt3/2)^k$.

The fixed circuit measures every data qubit. We take the parity of positions $m,m-2,\dots$ down to 2 for even $m$ and 3 for odd $m$. The selected axes are $(\hat z-\hat x)/\sqrt2$ except at position 2, where we use $(\hat z+\hat x)/\sqrt2$. Each minus axis estimates the parity of a pair with bias $1/\sqrt2$, and the plus axis estimates $x_2$ with the same bias independently of $x_1$. The ideal bias is $2^{-k\lfloor m/2\rfloor/2}$. In all controls we compare the guess with the same hidden parity $H$.

\subsection{Compensation and pre-registration}\label{sm:comp}

Before each campaign we estimated the phase accumulated by each waiting qubit using a common offset on all waiting qubits. We used eleven offsets spaced by $2\pi/11$ and $2500$ shots per offset. For qubit $i$ we selected the shots in which $x_{i-1}=1$ and all preceding qubits had been read correctly. We fitted its fraction of correct outcomes to $a+b\cos t+c\sin t$. The fitted maximum at $\Phi=\operatorname{atan2}(c,b)$ sets the virtual rotation $R_Z(-\Phi)$ applied before readout. We kept chains for which every fitted visibility $2\sqrt{b^2+c^2}$ was at least $0.85$.

For the scan prediction let $c_1$ be the fraction of correct first outcomes and $c_i$ for $i\ge2$ the mean of the measured $Z$ success probability and the fitted $X$ maximum capped at one, conditional on correct preceding outcomes. Assuming a random outcome in the wrong basis, initialise $(F_r,F_w)=(1,1)$ and for $i=m,\dots,2$ replace the pair by
\[
\big(c_iF_r-(1-c_i)F_w,\ (F_r-F_w)/2\big).
\]
The predicted score is $c_1F_r+(1-c_1)F_w$. We ranked eligible chains by this score. For each declared $k$ the product of the first $k$ predictions had to reach a threshold set before the scan. As a reference we used Eq.~\eqref{eq:rule-sm} with all observed absolute biases set to $0.002$, $N=80\,000$, $\varrho=0$ and $\delta=0.01$. The offset from this reference was $-0.02$ for the first campaigns up to five qubits, $+0.01$ for six to eight qubits and $+0.02$ for the five-qubit repetition. The actual test uses the observed coins of each run.

We declared $k$ before each scan. Before each run we fixed the null hypothesis, rule, significance level, chains, compensations and the digests of the compiled circuits and code. Job tags start with \texttt{prereg-} and contain the first 40 hexadecimal characters of the SHA-256 digest of the pre-registration. All 22 full digests match the local submission records. The 13 files of compiled circuits also match their recorded digests.

We inspected all 85 compiled circuits, including conditional blocks. They contain only single-qubit gates and no reference to a coin register after the preparation barrier. For every local label setting the programmed pulses give the intended state and restore the same phase frame. We checked the modified placebo preparation separately.

Each run contained eight witness circuits of $10\,000$ shots, $20\,000$ shots of the control with one round less for $m\ge3$, $10\,000$ shots each of the fixed control and placebo, and $30\,000$ shots for each tomography basis. In the placebo we moved the two rotations of the last qubit controlled by its own label to before the first pulse, where they cancel. With uniform labels the ideal score is zero. The recorded execution spans put the three tomography circuits first, over about $24$ to $28$~s, followed by the witness and control circuits over $27$ to $38$~s. The spans do not specify the exact order of shots within each group.

We used Claude (Anthropic) to develop and test the control and analysis code and for numerical searches. With Codex (OpenAI) we derived the explicit protocols and the bounds of Corollaries~\ref{cor:sharp} and~\ref{cor:sharp-local}, replayed the scans and controls and performed the tomography split and bootstrap. We used both tools to write the code for Figs.~1 and 2. Recalculating scores and decision lines from the stored bit arrays independently of the acquisition code reproduced all twelve primary decisions. The accompanying archive includes these checks, the original pre-registrations and a separate script for the retrospective tolerances.

\subsection{Runs}\label{sm:runs}

The nine scans, twelve witness runs and scrambled control used $804$~s of charged processor time in 22 jobs (Table~\ref{tab:scans}). The three-qubit scaling, initial five-qubit and scrambled control runs started $7.0$ to $7.2$ hours after their scans at 22:26~UTC on 9~December 2026. The other scans took place from 05:27 to 05:46~UTC on 10~December and the corresponding runs started within 17 minutes.

\begin{table}[!t]
\caption{\label{tab:scans}Campaigns and their scans. The columns give the chain length $m$, the time of the scan in December 2026 (UTC), the numbers of scanned and of eligible chains, the range of the fringe visibilities, the largest compensation $|\Phi|$ in radians, the range of the scores predicted for the eligible chains, the declared numbers of chains, the offset of the submission threshold from the reference line of Sec.~\ref{sm:comp}, and the number of jobs that followed the scan. The dagger marks the repetition with chains of five qubits and the letter c the campaign of the scrambled control.}
\begin{ruledtabular}
\begin{tabular}{@{}cccccccccc@{}}
$m$ & scan & scanned & eligible & visibility & $|\Phi|_{\max}$ & predicted & declared $k$ & gate & jobs\\ \hline
2 & 10 Dec 05:28 & 4 & 4 & 0.95--0.99 & 0.12 & 0.947--0.973 & 1 & $-0.02$ & 1 \\
3 & 9 Dec 22:26 & 14 & 13 & 0.80--1.00 & 0.31 & 0.916--0.961 & 1, 2, 4, 8, 12 & $-0.02$ & 5 \\
3$^{\rm c}$ & 9 Dec 22:26 & 2 & 2 & 0.96--0.99 & 0.11 & 0.940--0.961 & 1 & $-0.02$ & 1 \\
4 & 10 Dec 05:27 & 6 & 6 & 0.94--0.99 & 2.60 & 0.889--0.916 & 1, 2 & $-0.02$ & 2 \\
5 & 9 Dec 22:26 & 5 & 4 & 0.85--1.00 & 2.71 & 0.866--0.935 & 1, 2 & $-0.02$ & 2 \\
5$^\dagger$ & 10 Dec 05:45 & 6 & 6 & 0.91--0.99 & 0.59 & 0.867--0.904 & 1, 2 & $+0.02$ & 2 \\
6 & 10 Dec 05:39 & 4 & 4 & 0.93--0.98 & 2.44 & 0.837--0.857 & 1 & $+0.01$ & 0 \\
7 & 10 Dec 05:39 & 4 & 4 & 0.91--1.00 & 1.17 & 0.784--0.841 & 1 & $+0.01$ & 0 \\
8 & 10 Dec 05:40 & 4 & 4 & 0.87--0.99 & 0.88 & 0.741--0.810 & 1 & $+0.01$ & 0
\end{tabular}
\end{ruledtabular}
\end{table}

For chains of up to five qubits we submitted every declared $k$. The best scan predictions for six, seven and eight qubits were $0.857$, $0.841$ and $0.810$. All three fell below the reference line of $0.878$. No run followed.

Of the runs starting within 17 minutes of the scan, all but the two-chain repetition agreed with the prediction to within $0.01$. Those that waited seven hours scored $0.03$ to $0.09$ below prediction.

\begin{table*}[t]
\caption{\label{tab:runs}All runs, each with $N=80\,000$ shots. The start is the time (UTC) on 10~December 2026 at which the processor began the job and $\Delta t$ the time in hours since the scan of the campaign. The score $\hat W$ is given with the nominal binomial standard error $\sqrt{(1-\hat W^2)/N}$ in units of the last digit, the line is the right-hand side of Eq.~\eqref{eq:rule-sm} at $\delta=0.01$ and $\varrho=0$, rounded up, and $p$ is the $p$-value $\delta^\ast$ of (H0). The windows are the smallest and the largest score in ten windows of the recorded shot index. Decisions use unrounded quantities. The dagger marks the declared repetition.}
\begin{ruledtabular}
\begin{tabular}{@{}cccccccccc@{}}
$m$ & $k$ & job & start & $\Delta t$ & $\hat W$ & line & $\log_{10}p$ & windows & rejects\\ \hline
2 & 1 & \texttt{dcd3hbntgevs73f1qmn0} & 05:40 & 0.2 & 0.9718(8) & 0.7192 & $-784.3$ & 0.959--0.978 & yes \\
3 & 1 & \texttt{dcctbeqhqbjc73ad2pr0} & 05:28 & 7.0 & 0.9068(15) & 0.8780 & $-25.8$ & 0.615--0.946 & yes \\
3 & 2 & \texttt{dcctbeqhqbjc73ad2ps0} & 05:29 & 7.1 & 0.8827(17) & 0.7628 & $-207.8$ & 0.871--0.890 & yes \\
3 & 4 & \texttt{dcctbeo290vc73965if0} & 05:30 & 7.1 & 0.8058(21) & 0.5759 & $-481.3$ & 0.796--0.818 & yes \\
3 & 8 & \texttt{dcctbeso4aoc73fgm8p0} & 05:31 & 7.1 & 0.5974(28) & 0.3304 & $-537.5$ & 0.557--0.626 & yes \\
3 & 12 & \texttt{dcctbf7tgevs73f1hdv0} & 05:35 & 7.2 & 0.4904(31) & 0.1919 & $-644.1$ & 0.469--0.517 & yes \\
4 & 1 & \texttt{dcd3hbntgevs73f1qmng} & 05:44 & 0.3 & 0.9249(13) & 0.8780 & $-53.2$ & 0.914--0.933 & yes \\
4 & 2 & \texttt{dcd3hbihqbjc73adbuu0} & 05:41 & 0.2 & 0.8447(19) & 0.7627 & $-114.8$ & 0.837--0.850 & yes \\
5 & 1 & \texttt{dcctbiso4aoc73fgm910} & 05:37 & 7.2 & 0.8795(17) & 0.8813 & $-1.4$ & 0.835--0.918 & no \\
5 & 2 & \texttt{dcctbio290vc73965iog} & 05:38 & 7.2 & 0.7556(23) & 0.7659 & $0.0$ & 0.723--0.785 & no \\
5$^\dagger$ & 1 & \texttt{dcd3poko4aoc73fgvq7g} & 05:49 & 0.1 & 0.9104(15) & 0.8788 & $-28.4$ & 0.901--0.917 & yes \\
5$^\dagger$ & 2 & \texttt{dcd3poftgevs73f1r2s0} & 05:47 & 0.0 & 0.7600(23) & 0.7633 & $-1.0$ & 0.636--0.813 & no
\end{tabular}
\end{ruledtabular}
\end{table*}

Nine of the twelve runs reject (H0) under (A1) to (A3). Each was tested at $0.01$ as pre-registered. Comparing the twelve primary $p$-values with $0.01/12$ after the experiment gives the same decisions. All five three-qubit runs reject, with $p$ ranging from $1.7\times10^{-26}$ for one chain to $8.8\times10^{-645}$ for twelve. With one chain we guessed correctly in $76\,270$ of $80\,000$ shots ($\hat W=0.90675$). For $k\ge2$ the score per chain $\hat W^{1/k}$ was between $0.938$ and $0.947$. With twelve chains on $36$ data and $36$ coin qubits, we obtained $59\,616$ correct guesses and $\hat W/(\sqrt3/2)^k=2.76$.

The single chains at $m=2,3,4$ reject (H0) with the respective limits of zero, one and two rounds. The two four-qubit chains scored $0.8447$ against $0.7627$. These tests concern the limit on rounds in (H0), leaving the number used in individual shots undetermined.

For five qubits the scan predicted $0.935$ and $0.828$ for one and two chains. Both runs fell below their decision lines, scoring $0.8795$ against $0.8813$ and $0.7556$ against $0.7659$. After seeing these results we declared one repetition before its scan. We used six candidate chains, the same plan $k=1,2$ and the stricter threshold of Sec.~\ref{sm:comp}. The new layout excluded qubit 75, which had required compensations up to $2.7$~rad with visibilities of $0.87$ to $0.94$, qubit 139, whose visibility varied from $0.80$ to $0.98$, and coin 142, whose observed absolute bias reached $0.039$.

Both runs started within four minutes of the scan. With one chain $76\,416$ of $80\,000$ guesses were correct, giving $0.9104$ against $0.8788$ ($p=3.7\times10^{-29}$). With two chains we obtained $0.7600$ against $0.7633$. Only the one-chain repetition rejected (H0) among the four runs.

\subsection{Controls and secondary rules}\label{sm:controls}

\begin{table*}[t]
\caption{\label{tab:controls}Secondary rules and controls of the runs of Table~\ref{tab:runs}. The binomial $p$-value $p_{\rm b}$ belongs to (H0), the local line and $p_{\rm loc}$ belong to the rule for at most one round of arbitrary local operations on chains of three qubits with the ideal source, and the line without feed-forward uses $B_{\rm last}$. The scores of the readout with one round less and of the fixed readout are given with their nominal binomial standard errors in units of the last digit and are followed by the ideal biases. The last two columns are the score of the placebo, whose nominal standard error is $0.010$, and its largest equal-prior contrast in absolute value over the chains of the run.}
\begin{ruledtabular}
\begin{tabular}{@{}cccccccccccc@{}}
$m$ & $k$ & $\log_{10}p_{\rm b}$ & local line & $\log_{10}p_{\rm loc}$ & line, no f.f. & one round less & ideal & fixed & ideal & placebo & contrast\\ \hline
2 & 1 & $-1796.8$ & -- & -- & 0.7192 & -- & -- & 0.702(7) & 0.707 & $+0.019$ & 0.0017 \\
3 & 1 & $-97.0$ & 0.8803 & $-19.8$ & 0.7191 & 0.830(4) & 0.866 & 0.706(7) & 0.707 & $-0.009$ & 0.0013 \\
3 & 2 & $-427.0$ & 0.7676 & $-150.5$ & 0.5125 & 0.698(5) & 0.750 & 0.488(9) & 0.500 & $-0.004$ & 0.0051 \\
3 & 4 & $-672.8$ & 0.5860 & $-334.7$ & 0.2630 & 0.496(6) & 0.562 & 0.236(10) & 0.250 & $+0.006$ & 0.0040 \\
3 & 8 & $-604.8$ & 0.3429 & $-359.0$ & 0.0748 & 0.181(7) & 0.316 & 0.063(10) & 0.062 & $-0.003$ & 0.0045 \\
3 & 12 & $-684.0$ & 0.2029 & $-442.5$ & 0.0275 & 0.120(7) & 0.178 & $-0.002$(10) & 0.016 & $-0.008$ & 0.0051 \\
4 & 1 & $-198.7$ & -- & -- & 0.7190 & 0.800(4) & 0.866 & 0.484(9) & 0.500 & $+0.001$ & 0.0018 \\
4 & 2 & $-235.0$ & -- & -- & 0.5126 & 0.632(5) & 0.750 & 0.236(10) & 0.250 & $-0.001$ & 0.0010 \\
5 & 1 & $-6.8$ & -- & -- & 0.7203 & 0.785(4) & 0.866 & 0.486(9) & 0.500 & $+0.026$ & 0.0000 \\
5 & 2 & $-0.3$ & -- & -- & 0.5128 & 0.594(6) & 0.750 & 0.224(10) & 0.250 & $+0.001$ & 0.0037 \\
5$^\dagger$ & 1 & $-103.8$ & -- & -- & 0.7196 & 0.792(4) & 0.866 & 0.477(9) & 0.500 & $+0.013$ & 0.0023 \\
5$^\dagger$ & 2 & $-3.3$ & -- & -- & 0.5131 & 0.485(6) & 0.750 & 0.240(10) & 0.250 & $+0.009$ & 0.0025
\end{tabular}
\end{ruledtabular}
\end{table*}

Table~\ref{tab:controls} gives the controls and secondary tests. In every job with $m\ge3$ the control with one round less scored below its ideal bias $(\sqrt3/2)^k$. For three-qubit chains this control gave $0.830$ for one chain and $0.120$ for twelve. In the same jobs the two-round readout scored $0.90675$ and $0.4904$.

All five three-qubit runs exceed the higher line for at most one round of arbitrary local operations on the ideal source, with $p$ between $1.5\times10^{-20}$ and $3.2\times10^{-443}$. The fixed readout scored within three nominal standard errors of its ideal bias in every job. All twelve witness scores exceed the line for no feed-forward ($p<10^{-352}$), including the three that did not reject (H0).

In the ideal placebo the last state of each chain is independent of its own label. Its mean chain score is therefore proportional to the bias of the last coin. The observed placebo scores ranged from $-0.009$ to $0.026$ with nominal standard error $0.010$. To remove the unequal priors we dropped the factor $(-1)^{x_m}$ from the chain statistic and took half the difference of its conditional means for $x_m=0,1$. Across the 37 chains the absolute contrast was at most $0.0051$, within $1.8$ nominal standard errors of zero.

For the scrambled control on three qubits we prepared two ancillas in $\ket+$. We measured ancilla $i$ together with qubit $i$ and used the ancilla outcome in place of $z_i$ to control the Hadamard on qubit $i+1$. For uniform labels and independent unbiased ancillas both basis choices are correct with probability $1/4$. A wrong basis randomises at least one parity outcome, giving an overall bias of $1/4$. We took $40\,000$ shots of each readout in the same job. With data outcomes controlling the bases the score was $0.945$ and with ancilla outcomes it was $0.250$, with nominal standard errors of $0.002$ and $0.005$. In $9975$ scrambled shots both ancilla bits agreed with the corresponding data outcomes. The score was $0.945$ on this subset and $0.019$ on the remaining shots.

\subsection{Source and coins}\label{sm:source}

\begin{table*}[t]
\caption{\label{tab:tomo}Source and coins of the runs of Table~\ref{tab:runs}. The columns give the number of tomographed states, the largest and the rms distance of the measured Bloch vectors from the ideal ones, the source tolerance $\varrho^\ast$, the range over the chains of the bound for the measured source, the measured-source line with the margin of the score above it, the largest observed coin bias and the bias tolerance $\eta^\ast$. Descriptive lines are rounded up and tolerances down. Margins use unrounded values. Tolerances are listed for rejecting runs only.}
\begin{ruledtabular}
\begin{tabular}{@{}ccccccccccc@{}}
$m$ & $k$ & states & $\hat\rho_{\max}$ & $\hat\rho_{\rm rms}$ & $\varrho^\ast$ & chain bound & measured-source line & margin & $\max|\hat\eta|$ & $\eta^\ast$\\ \hline
2 & 1 & 6 & 0.055 & 0.035 & 0.252 & 0.716 & 0.7272 & $+0.245$ & 0.006 & 0.246 \\
3 & 1 & 10 & 0.072 & 0.052 & 0.029 & 0.879 & 0.8901 & $+0.017$ & 0.006 & 0.091 \\
3 & 2 & 20 & 0.071 & 0.040 & 0.067 & 0.871--0.876 & 0.7743 & $+0.108$ & 0.011 & 0.139 \\
3 & 4 & 40 & 0.095 & 0.044 & 0.077 & 0.868--0.881 & 0.5899 & $+0.216$ & 0.013 & 0.150 \\
3 & 8 & 80 & 0.119 & 0.045 & 0.069 & 0.865--0.881 & 0.3416 & $+0.256$ & 0.016 & 0.141 \\
3 & 12 & 120 & 0.083 & 0.039 & 0.074 & 0.863--0.874 & 0.1946 & $+0.296$ & 0.019 & 0.146 \\
4 & 1 & 14 & 0.075 & 0.045 & 0.047 & 0.872 & 0.8831 & $+0.042$ & 0.006 & 0.116 \\
4 & 2 & 28 & 0.064 & 0.037 & 0.046 & 0.868--0.870 & 0.7667 & $+0.078$ & 0.010 & 0.116 \\
5 & 1 & 18 & 0.081 & 0.041 & -- & 0.873 & 0.8844 & $-0.005$ & 0.038 & -- \\
5 & 2 & 36 & 0.078 & 0.046 & -- & 0.872--0.874 & 0.7737 & $-0.018$ & 0.039 & -- \\
5$^\dagger$ & 1 & 18 & 0.070 & 0.035 & 0.032 & 0.869 & 0.8805 & $+0.030$ & 0.015 & 0.097 \\
5$^\dagger$ & 2 & 36 & 0.105 & 0.049 & -- & 0.871--0.881 & 0.7791 & $-0.019$ & 0.014 & --
\end{tabular}
\end{ruledtabular}
\end{table*}

For tomography we measured every data qubit in $X$, $Y$ or $Z$ directly after preparation. Each Bloch component is the mean of $(-1)^z$ at fixed labels, with about $7500$ shots per basis for a two-label setting. The nominal rms sampling error per vector is about $0.016$. Across runs the rms distance from the ideal vectors ranged from $0.035$ to $0.052$ and the largest individual distance was $0.119$ (Table~\ref{tab:tomo}).

For two qubits all measured distances were below the pre-registered tolerance of $0.252$. In all eight rejecting runs with $m\ge3$ the largest distance exceeded $\varrho^\ast$, and in two the rms distance also exceeded it. With the tighter single-pass bound six of the eight maxima lie below $\varrho_{\rm sp}^\ast$ (Table~\ref{tab:sharp}). The exceptions are the single three-qubit chain and the one-chain five-qubit repetition. For the latter the maximum was $0.06990$ against $0.03204$ for the pre-registered bound and $0.05942$ for the tighter one.

For twelve three-qubit chains the one-round tolerance was $0.16007$ for single-pass readout and $0.15440$ for arbitrary local operations. At a stipulated $\varrho=0.10$ the two lines were $0.3660$ and $0.3786$, respectively, against $\hat W=0.4904$. A symmetric outcome error of probability $e$ in all three tomography bases would shorten the Bloch vector by a factor $1-2e$. Other measurement errors can also change its direction. We cannot infer from these distances whether the source satisfied either tolerance during the witness shots.

With the measured directions and radial intervals of Sec.~\ref{sm:measured}, the single-chain bounds for $m=3,4,5$ ranged from $0.863$ to $0.881$. In the nine rejecting runs the lines rose by at most $0.014$ relative to the pre-registered values. The smallest margin was $0.90675-0.89005=0.01670$ for one three-qubit chain. The bootstrap standard deviation of the line was $0.00215$ there and at most $0.00392$ across the nine runs, attained for two qubits. All nine scores exceeded the corresponding $99\%$ bootstrap quantile, $0.8948$ for one three-qubit chain.

\begin{table*}[!t]
\caption{\label{tab:halves}Sensitivity to the tomography records. $N_+$ counts correct witness guesses in $80\,000$ shots and $\hat W=2N_+/80\,000-1$. We used all witness shots in each column. The three descriptive lines use all $30\,000$ shots per tomography basis, the first $15\,000$ or the last $15\,000$, respectively. The last column gives the bootstrap standard deviation of the pooled line (Sec.~\ref{sm:measured}). The dagger marks the five-qubit repetition. Table~\ref{tab:runs} gives the primary decisions.}
\begin{ruledtabular}
\begin{tabular}{@{}cccccccc@{}}
$m$ & $k$ & $N_+$ & $\hat W$ & pooled & first half & second half & bootstrap s.d.\\ \hline
2 & 1 & $78\,872$ & 0.971800 & 0.727106 & 0.724766 & 0.729326 & 0.00392 \\
3 & 1 & $76\,270$ & 0.906750 & 0.890049 & 0.884196 & 0.896062 & 0.00215 \\
3 & 2 & $75\,307$ & 0.882675 & 0.774252 & 0.777946 & 0.770375 & 0.00256 \\
3 & 4 & $72\,230$ & 0.805750 & 0.589852 & 0.585081 & 0.594441 & 0.00286 \\
3 & 8 & $63\,896$ & 0.597400 & 0.341551 & 0.346476 & 0.336621 & 0.00235 \\
3 & 12 & $59\,616$ & 0.490400 & 0.194536 & 0.196307 & 0.194012 & 0.00167 \\
4 & 1 & $76\,997$ & 0.924925 & 0.883073 & 0.883808 & 0.882411 & 0.00227 \\
4 & 2 & $73\,788$ & 0.844700 & 0.766603 & 0.769002 & 0.768200 & 0.00251 \\
5 & 1 & $75\,179$ & 0.879475 & 0.884397 & 0.888709 & 0.882683 & 0.00189 \\
5 & 2 & $70\,222$ & 0.755550 & 0.773625 & 0.777334 & 0.770105 & 0.00264 \\
5$^\dagger$ & 1 & $76\,416$ & 0.910400 & 0.880425 & 0.879566 & 0.882213 & 0.00164 \\
5$^\dagger$ & 2 & $70\,401$ & 0.760025 & 0.779069 & 0.772413 & 0.788614 & 0.00254
\end{tabular}
\end{ruledtabular}
\end{table*}

We also split each $30\,000$-shot tomography circuit into two halves by recorded index before selecting labels. For each of the $426$ state settings and three bases we compared the two outcome distributions by a two-sided Fisher exact test, assuming exchangeability within that setting. In this exploratory comparison 13 of the $1278$ tests gave $p<0.01/1278$. For example, on qubit 79 in the eight-chain run, for $(x_{i-1},x_i)=(0,0)$ in the $Y$ basis, the frequencies of outcome one were $2346/3939$ and $1951/3847$. On qubit 106 in the single three-qubit chain, for $(1,0)$ in the $Z$ basis, they were $1929/3845$ and $2083/3729$. These changes could arise in the preparation, the measurement or both.

Using either half of tomography left all twelve scores on the same side of the measured-source line (Table~\ref{tab:halves}). For one three-qubit chain the lines were $0.88420$ and $0.89606$, the latter leaving a margin of $0.01069$. Neither the split nor the bootstrap enters the primary test.

\begin{table*}[t]
\caption{\label{tab:sharp}Largest measured displacement and source tolerances for the nine primary rejections. The pre-registered tolerance is $\varrho^\ast$. The retrospective bounds allow a single pass with at most $m-2$ rounds (sp) or arbitrary local operations with at most one round for $m=3$ (loc). We give distances and tolerances to five decimal places and round the decision lines at $\varrho=0.10$ and $\delta=0.01$ upwards. The dagger marks the declared repetition.}
\begin{ruledtabular}
\begin{tabular}{@{}ccccccccc@{}}
$m$ & $k$ & $\hat W$ & $\hat\rho_{\max}$ & $\varrho^\ast$ & $\varrho_{\rm sp}^\ast$ & $\varrho_{\rm loc}^\ast$ & single-pass line & local line\\ \hline
2 & 1 & 0.971800 & 0.05510 & 0.25270 & 0.49571 & -- & 0.7863 & -- \\
3 & 1 & 0.906750 & 0.07189 & 0.02918 & 0.05367 & 0.05008 & 0.9282 & 0.9296 \\
3 & 2 & 0.882675 & 0.07098 & 0.06722 & 0.14098 & 0.13718 & 0.8524 & 0.8555 \\
3 & 4 & 0.805750 & 0.09518 & 0.07783 & 0.17123 & 0.16627 & 0.7185 & 0.7259 \\
3 & 8 & 0.597400 & 0.11922 & 0.06907 & 0.14602 & 0.14033 & 0.5119 & 0.5234 \\
3 & 12 & 0.490400 & 0.08311 & 0.07406 & 0.16007 & 0.15440 & 0.3660 & 0.3786 \\
4 & 1 & 0.924925 & 0.07481 & 0.04753 & 0.09259 & -- & 0.9282 & -- \\
4 & 2 & 0.844700 & 0.06399 & 0.04666 & 0.09061 & -- & 0.8522 & -- \\
5$^\dagger$ & 1 & 0.910400 & 0.06990 & 0.03204 & 0.05942 & -- & 0.9290 & --
\end{tabular}
\end{ruledtabular}
\end{table*}

Across rejecting runs $\max|\hat\eta|=0.019$ and $\min\eta^\ast=0.09184$. The largest absolute coin correlation, $0.012$, occurred among the $276$ pairs of the eight-chain run (nominal standard error $0.0035$). For each coin we compared frequencies in ten windows by a $\chi^2$ test. The smallest $p$-value was $0.0447$ after correction for the coins within each run only. Neither check establishes independence or bounds the conditional biases.

\subsection{Variation with shot index and correlations between chains}\label{sm:stability}

The ten pre-registered windows pool $1000$ consecutive indices per witness circuit (Table~\ref{tab:runs}). An exploratory $\chi^2$ test of a constant score with nine degrees of freedom gave $p\ge0.14$ in five runs and $p<0.01$ in seven before correction across runs. The primary test allows changes of readout between shots.

With one three-qubit chain the first $375$ entries per witness circuit gave a pooled score of $0.073$ and the rest $0.939$. Under uniform interleaving the first group would cover about $1.2$~s of the $32.9$~s execution span. For $x_2=z_2=1$ we prepared and measured qubit 106 in $X$. Its outcome disagreed with $x_3$ in $1329/1465$ early shots ($90.7\%$) and $687/36\,704$ later shots ($1.87\%$). A phase shift close to $\pi$ could produce this pattern. We saw no comparable excursion in the same chain in the two-chain run about a minute later. We retained all $80\,000$ shots.

In two of the three runs that did not reject, the score fell as the last-qubit error rate rose. In the first run on one five-qubit chain this rate went from about $0.03$ to $0.07$ and back to $0.03$. The score fell from $0.915$ to $0.835$ and recovered to $0.918$. In the two-chain repetition, qubit 106 was last in the second chain. Its error rate was $0.10$ to $0.13$ in three consecutive windows and about $0.04$ otherwise. The scores were $0.64$ to $0.71$ and $0.78$ to $0.81$, respectively.

All absolute correlations between chain scores were below $0.007$ (nominal standard error $0.0035$) except for chains 1 and 11 in the twelve-chain run. Their scores had correlation $0.051$ and the last-qubit error indicators $0.049$. The error correlation was $0.001$ for $ZZ$ and $0.114$ for $XX$ when we selected the intended bases by the preceding labels. The actual bases depend on the preceding outcomes. With the same selection in $Z$ and $X$ tomography, we found $-0.006$ and $-0.005$, respectively, with nominal standard errors of about $0.012$. The origin of this correlation is unclear. Proposition~\ref{prop:product} allows classical coordination between chains.

Interleaved calibration shots could track drift. Joint preparation errors and isolation from the coin record would still need separate checks.


\end{document}